\documentclass[twocolumn,superscriptaddress,aps,pra]{revtex4-2}

\usepackage{graphicx}
\usepackage{amsmath}
\usepackage{amsthm}
\usepackage{amssymb}
\usepackage{latexsym}
\usepackage{array}
\usepackage[hypertexnames=false]{hyperref}
\usepackage{amsfonts}
\usepackage{dsfont}
\usepackage{mathrsfs}
\usepackage{verbatim}
\usepackage{bbold}
\usepackage[normalem]{ulem}
\usepackage{upgreek}
\usepackage{makecell}
\usepackage{adjustbox}
\usepackage{algorithm}
\usepackage{algpseudocode}
\usepackage{color}
\usepackage{bm}
\usepackage{times}
\usepackage{booktabs}
\usepackage{multirow}

\newcommand{\bra}[1]{\left<#1\right|}
\newcommand{\ket}[1]{\left|#1\right>}

\newcommand{\norm}[1]{\left\lVert#1\right\rVert}
\newcommand{\braket}[2]{\left<{#1}|{#2}\right>}
\newcommand{\ketbra}[2]{\ket{#1}\!\!\bra{#2}}
\newcommand{\tr}{\operatorname{Tr}}

\newcommand{\supp}{\operatorname{supp}}

\newcommand{\Exp}{\mathbb{E}}

\newtheorem{theorem}{Theorem}
\newtheorem{proposition}{Proposition}
\newtheorem{lemma}{Lemma}
\newtheorem{corollary}{Corollary}
\newtheorem{definition}{Definition}

\newcommand{\Id}{\hat{\mathds{1}}}
\newcommand{\acc}{p_{\rm acc}}
\newcommand{\PB}{P_{\rm B}}
\newcommand{\PE}{P_{\rm E}^{\star}}
\newcommand{\PJ}{P_{\rm joint}}
\newcommand{\BB}{\mathcal B}
\newcommand{\EE}{\mathcal E}
\newcommand{\LL}{L_\epsilon}
\newcommand{\CC}{\mathcal C}
\newcommand{\XX}{\mathbf X}

\newcommand{\epss}{\varepsilon_{\rm s}}
\newcommand{\KL}{D_{\rm KL}}
\newcommand{\kl}{\operatorname{kl}}
\newcommand{\ip}{\xrightarrow{\rm p}}
\newcommand{\dd}{\mathcal D}
\newcommand{\Ent}{H_{\min}^{\epss}}
\newcommand{\Loss}{\mathcal R}
\newcommand{\Ind}{\mathds{1}}
\newcommand{\DI}{D_{\rm DI}}
\newcommand{\Tb}{T_{\rm g}}
\newcommand{\btest}{b_{\rm sam}}
\newcommand{\btrain}{b_{\rm tr}}
\newcommand{\bval}{b_{\rm val}}
\newcommand{\beve}{b_{\rm E}}
\newcommand{\bjoint}{b_{\rm all}}
\begin{document}
\title{Device-independent quantum secure PAC learning of classical concepts}

\author{Goeun Lee}
\affiliation{Department of Quantum Information, Yonsei University, Incheon 21983, Republic of Korea}

\author{Wooyeong~Song}
\affiliation{Quantum Network Research Center, Korea Institute of Science and Technology Information, Daejeon 34141, Korea}

\author{Kyoungho~Cho}
\affiliation{Institute for Convergence Research and Education in Advanced Technology, Yonsei University, Seoul 03722, Republic of Korea}
\affiliation{Department of Statistics and Data Science, Yonsei University, Seoul 03722, Republic of Korea}
\affiliation{Department of Quantum Information, Yonsei University, Incheon 21983, Republic of Korea}

\author{Minsu~Kim}
\affiliation{Institute for Convergence Research and Education in Advanced Technology, Yonsei University, Seoul 03722, Republic of Korea}
\affiliation{Department of Quantum Information, Yonsei University, Incheon 21983, Republic of Korea}

\author{Jeongho~Bang}\email{jbang@yonsei.ac.kr}
\affiliation{Institute for Convergence Research and Education in Advanced Technology, Yonsei University, Seoul 03722, Republic of Korea}
\affiliation{Department of Quantum Information, Yonsei University, Incheon 21983, Republic of Korea}

\date{\today}

\begin{abstract}
How many labeled examples are sufficient for an authorized learner to generalize, yet insufficient for an eavesdropper to do so? We address this question in the framework of probably approximately correct (PAC) learning by exploiting Bell correlations. Our central idea is to use the same quantum correlations to transmit classical labels and to certify a difference in the ability to learn from them. For a target drawn uniformly from a growing family of orthogonal Boolean functions, we identify a range of sample sizes in which the authorized learner succeeds and the eavesdropper fails with probability approaching unity, provided that the devices pass a Bell test reliably. This separation holds even for uncharacterized devices with memory. Remarkably, the width of the certified interval, measured in target bits per training label, equals the information advantage guaranteed for a single unbiased label. These findings bring the ability to generalize within the scope of device-independent certification and suggest a design principle for secure machine learning over quantum networks, linking the sample budget to the quality of quantum communication.
\end{abstract}

\maketitle

\section{Introduction}\label{sec:intro}

Secure machine learning is concerned with protecting both the learning process and the information acquired through it. Much effort has been devoted to ensuring that a learner can make reliable predictions in the presence of deliberate changes to the data~\cite{Biggio2018}. Even when the data are intact and the learner performs as intended, the ability to make these predictions may itself be worth protecting. For instance, a company may be willing to supply the results of a classification procedure to a client and yet wish to retain control over who can reproduce the procedure~\cite{Tramer2016}.

A concept holder, the party responsible for distributing labels, faces a particularly interesting version of this problem when deciding how many examples to supply to a learner. Suppose that the concept holder assigns labels to publicly known inputs and sends them to an authorized learner. An individual label may reveal very little to an eavesdropper. What makes the examples valuable to both parties, however, is that the concept holder applies the same rule throughout. Even partial knowledge of the labels may eventually enable the eavesdropper to predict the answers to questions that the concept holder has never been asked. Thus, the very property that makes learning possible also puts the knowledge being taught at risk. The framework of probably approximately correct (PAC) learning~\cite{Valiant1984,Blumer1989} provides a natural way to address this tension by judging both parties according to their ability to make accurate predictions on new inputs. How many examples can the concept holder supply so that, with high probability, the authorized learner acquires this ability while the eavesdropper fails to do so, even when free to choose any prediction rule?

The difficulty lies in establishing what the eavesdropper can actually learn. Earlier studies of quantum secure learning identified conditions under which a limited number of examples affords a learning guarantee to the authorized learner alone~\cite{Song2021,Bang2025}. More recently, the number of examples required for learning and validation was related to the quality of the quantum channel carrying the labels~\cite{Bang2026}. An eavesdropper who lacks a learning guarantee may nevertheless learn quite reliably. Even a stringent bound on the information available about each label leaves open what the eavesdropper can infer from the collection as a whole. This raises a more fundamental question about the physical origin of the difference between the two parties' learning abilities. In quantum cryptography, Bell correlations~\cite{Bell1964} allow distant parties to certify the secrecy of a shared key without a detailed characterization of their devices~\cite{Acin2007,Pironio2009,Vazirani2014,ArnonFriedman2018}. Here, we ask whether experimentally observed quantum correlations can certify \emph{who can learn a classical rule} from an entire exchange of examples.

Our central idea is to use the same Bell correlations to transmit the labels and to assess the learning abilities of both parties. The concept holder and the learner play the magic square game~\cite{Mermin1990,Peres1990,Brassard2005} using two isolated quantum devices whose internal workings need not be known. They test a fraction of the outcomes and use the remaining ones directly to convey the labels. Each disagreement produces one erroneous label for the learner, while the monogamy properties of quantum correlations~\cite{Pawlowski2009,Toner2009,TFKW2013,JainKundu2025,CT2025} restricts what an eavesdropper can infer from the entire public exchange. For a target chosen uniformly from a growing family of orthogonal Boolean functions, we identify a range of sample sizes in which the learner succeeds and the eavesdropper fails in the same execution with probability approaching unity, provided that the devices pass the test reliably. Remarkably, the information advantage guaranteed for a single unbiased label reappears as the width of this range when measured in target bits per training label. We further establish when this separation persists even if the devices retain memory of their previous interactions.

Our findings suggest a design principle for secure machine learning in which the number of examples supplied and the quality of their transmission are chosen together. The ability of a learner to generalize from imperfect data gives the concept holder a degree of freedom in protecting the knowledge being conveyed. In particular, the concept holder can have a compelling reason to stop supplying examples even when additional data might improve the learner's predictions. This perspective also opens up an opportunity for the development of new applications of quantum networks and, ultimately, the quantum internet. A provider could use distributed entanglement to teach a remote client a classification rule while limiting the ability of an eavesdropper to acquire the same predictive capability. Understanding which learning tasks can be supported in this way, and what quantum resources they require, offers a promising direction for developing secure learning as a service over quantum networks.

\section{Learning a classical function with Bell correlations}\label{sec:protocol}

\subsection{Examples and prediction errors}

We call the concept holder Alice, the authorized learner Bob, and the eavesdropping learner Eve. Let $\CC=\{c_j\}_{j=1}^d$ be a known class of distinct functions from a finite set $\mathcal X$ to $\{0,1\}$, with $d\geq 2$. A trusted classical processor at Alice's site holds the target index $J$. For each independent input $X_i$ drawn from a distribution $\dd$, the true label is $Y_i=c_J(X_i)$. We write
\begin{eqnarray}
 \Loss_j(h)=\Pr_{X\sim\dd}\{h(X)\ne c_j(X)\}
 \label{eq:risk}
\end{eqnarray}
for the error of a fixed prediction rule on a new input. Any fresh randomness used by $h$ in making a prediction is included in Eq.~(\ref{eq:risk}). Randomness in the choice of $h$ enters the probability of learning.

Our running example is $c_j(x)=x_j$ on uniformly distributed $d$-bit strings. Here, the learning amounts to finding which input bit determines the label. The property of the example that we use can be stated quite simply.

\begin{definition}[Orthogonal functions]\label{def:ortho}
The class is orthogonal under $\dd$ if, for any distinct $j,l$,
\begin{eqnarray}
 \Pr_{X\sim\dd}\{c_j(X)\ne c_l(X)\}=1/2.
 \label{eq:ortho}
\end{eqnarray}
Equivalently, the sign functions $f_j(x)=(-1)^{c_j(x)}$ are orthonormal in $L^2(\dd)$.
\end{definition}

For a second example take $s$ uniform input bits and the $2^s$ parity functions $c_a(x)=a\cdot x\bmod 2$, $a\in\{0,1\}^s$. For $a\ne a'$ one can flip an input bit on which $a$ and $a'$ differ. This pairs each input where the two answers agree with one where they disagree. We thus have Eq.~(\ref{eq:ortho}) also for this familiar system of functions~\cite{ODonnell2014}. In this example $s=\log_2 d$ input bits suffice, and the candidate label bits in a row are highly dependent.

\subsection{Physical setting}

Alice and Bob each have a device. The devices and Eve can initially share an arbitrary state $\hat{\rho}_{D_{\rm A}D_{\rm B}E_0}$, independent of the target and the subsequent random choices. All dimensions are finite, with no prescribed upper bound. A device can keep its entire local history and update its quantum memory on every use. During the games the two laboratories are isolated from each other and from Eve. The classical processing, fresh local randomness, and authenticated public communication are trusted. Only the messages specified below are released. In particular, the device memories are kept isolated after the experiment~\cite{Barrett2013}. We make a statement about one execution.

Here, we use the magic square game~\cite{Mermin1990,Peres1990,Brassard2005,Xu2022}. Alice receives a row number $U$ and Bob a column number $V$, sampled uniformly and independently from $\{0,1,2\}$. The row of three bits supplied by Alice has even parity and Bob's column has odd parity. Their entries at the intersection are $A$ and $B$. The players win if $A=B$. A fixed classical assignment cannot win on all nine pairs, since the parity of all entries computed by rows would disagree with that computed by columns. Shared randomness cannot increase the classical winning probability above $8/9$. Quantum mechanics allows a perfect strategy, given explicitly in Appendix~\ref{app:cert}.

\subsection{Protocol}

\begin{figure}[t]
\centering
\includegraphics[width=0.85\columnwidth]{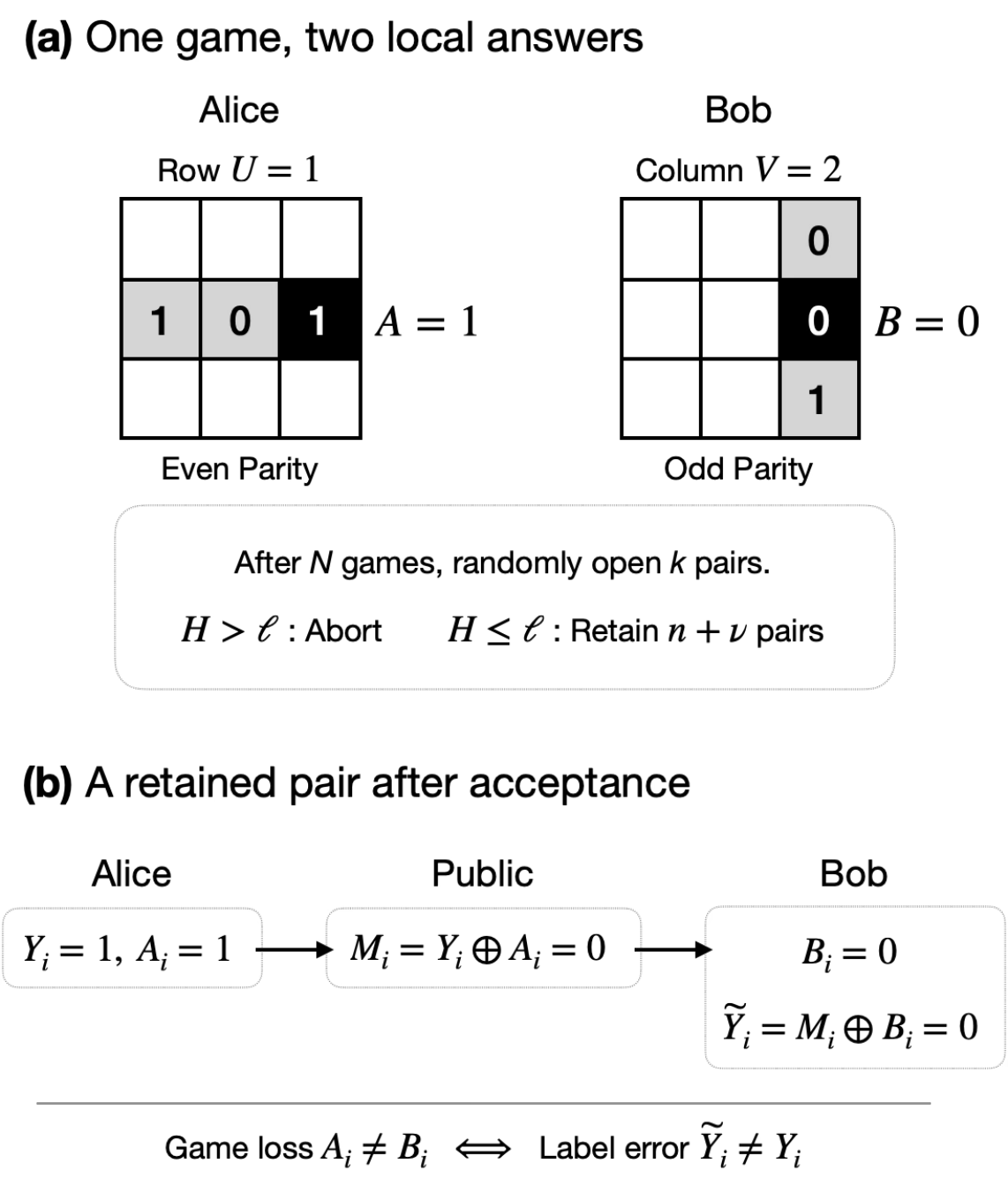}
\caption{A label error from a lost game. (a) Alice supplies an even row and Bob an odd column. The black cells mark the same intersection. Once all answers are recorded, the parties announce the questions and count the losses $H$ in $k$ randomly chosen games. They abort if $H$ exceeds the tolerance $\ell$. (b) If this pair is retained and the test passes, Alice uses her bit to mask a label. Eve sees the public input and message in addition to the test record and holds her own quantum system. The devices receive neither the input nor the label.}
\label{fig:protocol}
\end{figure}

Choose positive integers $k,n,v$, write $m=n+v$ and $N=k+m$, and fix a test tolerance $0\leq t<1/2$. The protocol parameters are set independently of $J$, which cannot influence the games or any communication before acceptance. A positive integer $M_H$ specifies the required number of consecutive matches in validation. The order of the operations matters (see Fig.~\ref{fig:protocol}).

\begin{enumerate}
\item \emph{Play.}---Supply fresh questions in each of $N$ games. Replace any missing or invalid answer locally with a predetermined legal answer. Keep every round. After the last game announce all questions and compute the intersection bits $A_i^{\rm raw}$ and $B_i^{\rm raw}$. Write $Z_i=A_i^{\rm raw}\oplus B_i^{\rm raw}$.

\item \emph{Sample.}---Draw an independent uniform random permutation and make it public. Open both intersection bits in the first $k$ positions of the permutation. Write $H$ for the number of losses there. Accept on the event
\begin{eqnarray}
 \Omega=\{H\leq\ell\},\quad \ell=\lfloor kt\rfloor,\quad
 \acc=\Pr(\Omega).
 \label{eq:test}
\end{eqnarray}
Otherwise abort. No example has yet been supplied. Denote the remaining pairs in their permuted order by $(A_i,B_i)$, $1\leq i\leq m$.

\item \emph{Supply examples.}---On acceptance draw the $m$ fresh public inputs $\XX=(X_i)_{i=1}^m$, independently of $J$ and of the entire experiment so far. The matrix of candidate labels has entries $C_{ij}=c_j(X_i)$. Alice sends the $m$ bits $M_i=Y_i\oplus A_i$ on a fixed schedule. Bob obtains
\begin{eqnarray}
 \widetilde Y_i &=& M_i\oplus B_i,\nonumber\\
 \widetilde Y_i\oplus Y_i&=& A_i\oplus B_i .
 \label{eq:identity}
\end{eqnarray}
Neither the learning inputs nor the labels are fed to the devices.

\item \emph{Train and validate.}---On the first $n$ examples Bob chooses a column minimizing the number of disagreements with $\widetilde Y^n$, resolving ties by a fixed rule. He freezes the corresponding hypothesis $h_{\rm B}$. In the remaining $v$ examples he waits for $M_H$ consecutive agreements between $h_{\rm B}(X_i)$ and $\widetilde Y_i$. His hypothesis, decisions and stopping time remain private. Alice sends all $m$ messages even if Bob finishes early.
\end{enumerate}

\subsection{What counts as successful learning?}

We define $J$ on every trial, even one that is aborted. Bob has to meet the accuracy and completion requirements of Ref.~\cite{Bang2026}. Eve is allowed one joint measurement after receiving all public information, and may output any classical prediction rule $h_{\rm E}$, including a randomized one outside $\CC$. There is no restriction on her computation. She may also guess on an aborted trial.

\begin{definition}[Learning probabilities]\label{def:events}
For fixed $0<\epsilon<1/2$, let $\BB$ be the event that $\Omega$ occurs, $\Loss_J(h_{\rm B})\leq\epsilon$, and validation finishes within $v$ trials. Let $\EE$ be the event $\Loss_J(h_{\rm E})\leq\epsilon$. For each device strategy set
\begin{eqnarray}
&& \PB = \min_j\Pr(\BB\mid J=j), \nonumber \\
&& \PE = \sup_{\mathcal A}\Pr(\EE), \nonumber \\
&& \PJ = \inf_{\mathcal A}\Pr(\BB\cap\EE^c).
 \label{eq:criteria}
\end{eqnarray}
The optimization is over all strategies $\mathcal A$ available to Eve without prior knowledge of $J$. In probabilities involving Eve, $J$ is uniform.
\end{definition}

Thus, $\PB$ is a guarantee for every target, whereas $\PE$ measures the best performance for a hidden uniform target. A rule fixed in advance can always predict one particular target perfectly. We ask for a separation in the sense $\PJ\to1$, which counts an abort as a failure for Bob. We measure sample complexity, with no assumption of computational efficiency. Throughout, $h_2$ denotes the binary entropy in bits, with $0\log_2 0=0$.

\subsection{Information about a label and about a rule}

A simple classical example explains why we have defined Eve's success in terms of her predictions. For this example only, replace the game and the transmission of labels by the following experiment. The input consists of two independent fair bits $X_1,X_2$, drawn afresh each time. Alice chooses $J=1$ or $2$ with equal probability, once and for all, and supplies $Y=X_J$. Bob receives every label correctly. Independently on each trial Eve sees the label with probability $\rho$ and an erasure otherwise. Write $B$ and $E$ for their respective records of one label, and $I$ for mutual information in bits. Since the public input leaves one bit of uncertainty precisely when $X_1\ne X_2$, we have
\begin{eqnarray}
 I(Y;B\mid X)-I(Y;E\mid X)=(1-\rho)/2 .
 \label{eq:two}
\end{eqnarray}
Yet seeing just one label for such an input identifies the rule. In its absence both choices remain equiprobable. Hence, Eve's best probability of identifying the rule after $m$ examples is
\begin{eqnarray}
 P_{\rm guess}(J\mid X^m E^m)=1-\frac12(1-\rho/2)^m.
 \label{eq:erasure}
\end{eqnarray}
For every $0<\rho<1$ the advantage in Eq.~(\ref{eq:two}) is positive, yet Eve eventually predicts as accurately as Bob. Also, with only $d$ possible rules she can always guess one and succeed with probability at least $1/d$. To make her success probability tend to zero, we must therefore allow the number of possible rules to grow with the sample size.

\section{Separation of learning probabilities}\label{sec:main}

\subsection{An interval of sample budgets}

To compare different learning problems, we specify the number $\log_2 d$ of bits needed to identify a target among $d$ equiprobable candidates. Write $R$ for the limiting value of $(\log_2 d)/n$, measured in bits per training label. Increasing $R$ makes it more difficult for either party to learn. The question is whether there is a range in which this difficulty becomes insurmountable for Eve while Bob can still learn reliably.

\begin{theorem}[Separation in one execution]\label{thm:main}
Consider any sequence of classes satisfying Eq.~(\ref{eq:ortho}). Fix $0<\epsilon<1/2$ and $M_H\geq1$. Let $k=v=\lceil\sqrt n\rceil$, $t=t_n\to u\in[0,1/2)$ and $\log_2 d=Rn+o(n)$. Suppose
\begin{eqnarray}
\displaystyle\frac{57}{400}+9u<R<1-h_2(u).
 \label{eq:interval}
\end{eqnarray}
There is a constant $c>0$ such that, writing $\eta_n=2^{-c\sqrt n}$, we have for all sufficiently large $n$ and all devices in Sec.~\ref{sec:protocol}
\begin{eqnarray}
&& \acc-\eta_n \leq \PB\leq\acc, \nonumber \\
&& \PE \leq \eta_n+(1-\acc)\LL/d, \nonumber \\
&& \acc-\eta_n \leq \PJ\leq\acc,
 \label{eq:main}
\end{eqnarray}
where one can take
\begin{eqnarray}
 \LL=\begin{cases}
 1,&0<\epsilon<1/4,\\
 \min\{d,\lfloor(1-2\epsilon)^{-2}\rfloor\},&1/4\leq\epsilon<1/2 .
 \end{cases}
 \label{eq:list}
\end{eqnarray}
Consequently,
\begin{eqnarray}
 \acc\to1 \Longleftrightarrow (\PB\to1,\ \PE\to0) \Longleftrightarrow \PJ \to 1 .
 \label{eq:equiv}
\end{eqnarray}
\end{theorem}

\begin{proof}[Proof sketch]
A random test bounds the probability that Alice and Bob accept and retain too many erroneous labels. Given the error positions, each competing function disagrees with Bob's decoded string on half the inputs on average. Counting nearby strings gives the upper endpoint in Eq.~(\ref{eq:interval}). For the lower endpoint we bound the entropy of the whole string used by Alice to mask the labels. A predictor with error at most $\epsilon$ singles out a list of at most $\LL$ possible targets. Even with quantum side information, Eve's probability of placing $J$ on this list decreases to zero above the lower endpoint. On abort the index remains uniform. We give the finite bounds in Theorem~\ref{thm:finite} (later) and the limiting argument in Appendix~\ref{app:learning}.
\end{proof}

For example, when $u=0.01$, the endpoints are $0.2325$ and approximately $0.91921$. With $R=1/2$ Alice can teach Bob which of $2^s$ functions she has chosen using $n=2s$ training labels, in addition to the test and validation rounds. Conversely, specifying the target size $s=\log_2 d$ gives a reason to limit the number of examples. At leading order the sufficient range is
\begin{eqnarray}
 \frac{s}{1-h_2(u)}< n <\frac{s}{57/400+9u}.
 \label{eq:budget}
\end{eqnarray}
Here and below a statement about this asymptotic interval presumes that $s$ and $n$ grow together with their ratio strictly inside Eq.~(\ref{eq:interval}).

\subsection{What is certified by the game?}

The difference between the endpoints is
\begin{eqnarray}
 \DI(u)=\frac{343}{400}-9u-h_2(u).
 \label{eq:width}
\end{eqnarray}
It is positive for $0\leq u<u_{\rm DI}$ with $u_{\rm DI}\simeq0.0592338$. To understand why this particular expression occurs, let us first examine what the same devices can do for a single bit.

\section{From a game outcome to a prediction}\label{sec:reason}

\subsection{Monogamy of the correlations}

For one game, let $p=\Pr(A=B)=1-z$. Let Eve hold an arbitrary extension of the devices' state and know both questions. Write $F=UVE$ for this information and $p_g=P_{\rm guess}(A\mid F)$ for her optimal probability of guessing Alice's intersection bit before any label is sent. Introduce the affine function $g(z)=343/400-9z$.

\begin{theorem}[One use of the devices]\label{thm:game}
For independent uniform questions and any allowed state and measurements,
\begin{eqnarray}
&& (2p_g-1)+\frac92(2p-1) \leq \frac{1857}{400},
\label{eq:mono} \\
&& H(A\mid F)\geq g(z).
\label{eq:g}
\end{eqnarray}
Here $H$ is the conditional von Neumann entropy in bits. For a fair bit $Y$ independent of the game, let $M=Y\oplus A$ and $\widetilde Y=M\oplus B$. Then
\begin{eqnarray}
 I(Y;\widetilde Y)-\chi(Y;MF)\geq \DI(z),
 \label{eq:one-bit}
\end{eqnarray}
where $\chi$ denotes the Holevo information.
\end{theorem}

\begin{proof}[Proof sketch]
We bound the weighted sum of the two correlations using positivity of moment matrices~\cite{NPA2008}. The construction of the integer certificate and the bounds on the residual appear in Appendix~\ref{app:cert}. The two states available to Eve for label values 0 and 1 have trace distance $2p_g-1$. This bounds their Holevo information for a fair input~\cite{Audenaert2014}, which equals $1-H(A\mid F)$. Since the crossover probability at Bob's end is $z$, Eq.~(\ref{eq:one-bit}) follows. Appendix~\ref{app:bit} gives the derivation, including the case of biased inputs.
\end{proof}

In the three-party game of Ref.~\cite{CT2025} one asks if Alice, Bob, and Eve can all agree. In Eq.~(\ref{eq:mono}) we count a correct guess by Eve even in a game lost by Alice and Bob. Such a guess enables Eve to recover precisely a label that Bob reads incorrectly. This is why we use separate weights for the two correlations.

The sufficient condition $\DI(z)>0$ plays the role of Eq.~(49) of Ref.~\cite{Bang2026}. In that setting the corresponding function was $1-2h_2(\eta)$ for a sifted error rate $\eta$, leading to a threshold of approximately $11\%$. Here, the loss is measured in a Bell game. These percentages refer to different experiments. In particular, a crossover probability alone would also be compatible with Eve holding a copy of $Y$. It is the manner in which the two bits in Eq.~(\ref{eq:identity}) are obtained that restricts the possible extensions to Eve.

\subsection{What becomes of the one-bit bound?}

When the input $x$ is public, the prior on a coordinate label is $\sum_j x_j/d$, which need not be $1/2$. More importantly, all the labels use the same index $J$. Adding Eq.~(\ref{eq:one-bit}) over examples would miss both facts.

We first make a statement about the mask alone. Let $Q$ consist of Eve's system and all the information released through the test, including the permutation and both opened strings. Given $\acc\geq p_\star>0$ we obtain, on the normalized accepted state,
\begin{eqnarray}
&& \Ent(A^m\mid Q) \geq H_*=Ng(t)-\Delta-\Lambda, \nonumber \\
&& \Lambda = k+\log_2\sum_{j=0}^{\ell}\binom kj.
 \label{eq:entropy}
\end{eqnarray}
Here $\Ent$ denotes the smooth conditional min-entropy with smoothing parameter $\epss$ in purified distance~\cite{Tomamichel2010,Tomamichel2016}. We give the convention and the correction $\Delta$ in Appendix~\ref{app:geat}, Eq.~(\ref{eq:geat-delta}). Following Ref.~\cite{CT2025}, we introduce auxiliary flags that keep the test scores recoverable throughout the entropy calculation. We then apply entropy accumulation~\cite{EAT,EAT2,GEAT,Metger2023}. Conditioning on the prescribed number of tests reproduces the actual sampling procedure. The cost $\Lambda$ accounts for the information released by opening the test pairs.

At this point Alice has yet to supply any label. The next step describes what happens when she sends \emph{all} the messages.

\begin{lemma}[A public set of label strings]\label{lem:mask}
Let $J$ be uniform, $C$ a public matrix of $d$ binary columns of length $m$, and $(A^m,Q)$ a classical mask and side information. Suppose $J$, $C$, and the joint system $(A^m,Q)$ are mutually independent before transmission and $\Ent(A^m\mid Q)\geq H_*$. Publish $M=A^m\oplus C_J$, where $C_J$ denotes column $J$. For every $c$ in the support of $C$ and any measurement on $Q$ producing a list $\mathcal L$ of at most $L$ indices,
\begin{eqnarray}
 \Pr(J\in\mathcal L\mid C=c)
 \leq L\,2^{m-H_*}/d+\epss .
 \label{eq:decode}
\end{eqnarray}
The measurement may depend on $c$ and $M$. The columns may repeat.
\end{lemma}

\begin{proof}[Proof sketch]
For every possible message, add the measurement effects whose lists contain a given index. Summing these effects over the indices gives at most $L$ times the identity. The operator inequality defining smooth min-entropy can therefore be applied once to the entire success event. See Appendix~\ref{app:learning}.
\end{proof}

For $\epsilon<1/4$, two distinct functions satisfying Eq.~(\ref{eq:ortho}) cannot both be approximated by the same rule to within $\epsilon$. This simple observation ceases to hold at $\epsilon=1/4$. For example, the OR of two uniform bits has error $1/4$ for each of $x_1$, $x_2$, and $x_1\oplus x_2$. Nevertheless, Bessel's inequality limits the number of functions that one rule can approximate, giving the factor used in Eq.~(\ref{eq:list}). Thus, even a prediction only slightly better than random guessing entails a nontrivial restriction on the possible targets.

\subsection{Finite numbers of examples}

Choose $t<q<1/2$, put $r=\lfloor mq\rfloor$, and require $r/n<1/2$. Take $0<\epss,p_\star<1$ and $1<\alpha<3/2$ in Eq.~(\ref{eq:geat-delta}). Define
\begin{eqnarray}
 \btest&=&\exp[-2k(m/N)^2(q-t)^2],\nonumber\\
 \btrain&=&(d-1)2^{-n[1-h_2(r/n)]},\nonumber\\
 \bval&=&\left[1-\left(1-\frac{r}{n+1}\right)^{M_H}\right]^{\lfloor v/M_H\rfloor},\nonumber\\
 \beve&=&\min\{1,\epss+\LL\,2^{m-H_*}/d\}.
 \label{eq:terms}
\end{eqnarray}
An empty product in $\bval$ equals one. The first three quantities account, respectively, for sampling, training, and completion of validation. The last bounds Eve's success on acceptance whenever $\acc\geq p_\star$.

\begin{theorem}[Finite sample bounds]\label{thm:finite}
For the protocol of Sec.~\ref{sec:protocol} under Eq.~(\ref{eq:ortho}), let
\begin{eqnarray}
 \bjoint=\max\{p_\star,\btest+\btrain+\bval+\beve\}.
 \label{eq:all}
\end{eqnarray}
For every $j$,
\begin{eqnarray}
 \Pr(\Omega\cap\BB^c\mid J=j)
 \leq \btest+\acc(\btrain+\bval).
 \label{eq:finiteB}
\end{eqnarray}
If $\acc\geq p_\star$, then $\sup_{\mathcal A}\Pr(\EE\mid\Omega)\leq\beve$. For every $\acc$, including zero,
\begin{eqnarray}
 \sup_{\mathcal A}\Pr\{\Omega\cap(\BB^c\cup\EE)\}\leq\bjoint .
 \label{eq:finite}
\end{eqnarray}
Equation~(\ref{eq:main}) holds with $\eta_n$ replaced by $\bjoint$.
\end{theorem}

\begin{proof}[Proof sketch]
Conditioning on the classical error pattern, we use sampling without replacement to bound the chance of retaining more than $r$ errors on acceptance. We analyze validation in the original random order, before conditioning on the training decision. For Eve we keep the quantum state averaged over undisclosed errors and apply Lemma~\ref{lem:mask}. If $\acc<p_\star$, the whole accepted branch already has probability below $p_\star$. The details are in Appendix~\ref{app:learning}.
\end{proof}

\begin{figure*}[t]
\centering
\includegraphics[width=0.80\textwidth]{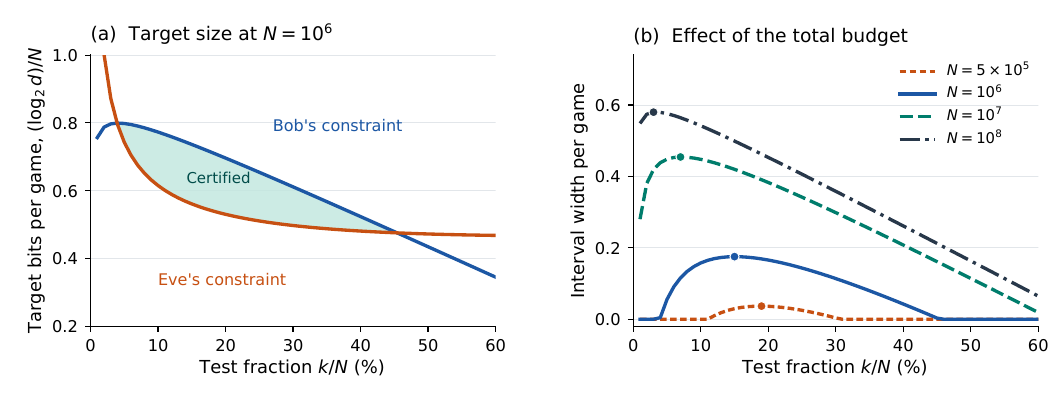}
\caption{Allocation of a finite number of games. (a) For $10^6$ games, the upper and lower boundaries are the sufficient constraints on $(\log_2d)/N$ from training and from Eve's success probability. The shaded region satisfies both. (b) Width of the resulting interval per game. Dots indicate the largest width among the test fractions examined for each $N$. A zero width means that the chosen bounds certify no interval. We take $t=0.01$, $M_H=2$, $v=100$, $\epsilon=0.1$, and assume $Q_N\leq0.005$ almost surely, as defined in Sec.~\ref{sec:complete}. Each feasible point guarantees $\PJ\geq1-5\cdot2^{-23}$. Lines connect the calculations at integer percentages. Details are given in Appendix~\ref{app:numeric}.}
\label{fig:allocation}
\end{figure*}

How many games should one set aside for testing? Figure~\ref{fig:allocation} illustrates two competing effects. Initially, using more games to test the devices reduces the uncertainty in the number of erroneous labels and the entropy correction. Eventually, the loss of training examples becomes appreciable. For $10^6$ games, the largest interval on the grid is obtained by testing $15\%$ of the pairs. For $10^8$ games this fraction falls to $3\%$. These choices maximize the width for the stated estimates and grid. They are not universal prescriptions.

A comparison is useful here. If the devices act independently and identically, and a bound on the loss probability is known, much smaller examples can be evaluated directly. For $d=2^{20}$ coordinate projections, a loss probability of at most $1\%$, and $M_H=2$, we obtain a joint success probability above $0.99007484$ with 40 training and four validation examples. This count excludes the cost of estimating the loss probability. Appendix~\ref{app:product} derives the result and its relation to the sample budgets of Ref.~\cite{Bang2026}.

\section{When will the learner finish?}\label{sec:complete}

\subsection{Two devices with the same single-round statistics}

A natural way to assess the performance of an implementation is to look at the loss probability in each game. Consider the following two implementations. Write $h=\lfloor0.03N\rfloor$. In the first, the devices lose in a block of $h$ consecutive positions, shifted cyclically by a uniform random amount. In the second, they use a shared random bit to choose between no losses and a uniformly shifted block of $2h$ losses. On a winning position they play the perfect quantum strategy of Appendix~\ref{app:cert}. On a losing position Alice returns 000 and Bob returns 111. Both answers satisfy the parity conditions. A shared schedule and a local counter suffice.

\begin{figure}[t]
\centering
\includegraphics[width=0.85\columnwidth]{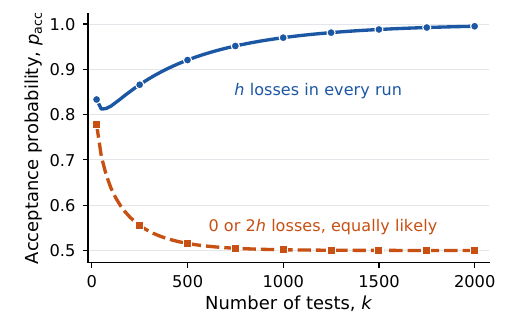}
\caption{Acceptance with identical single-round statistics. We evaluate the hypergeometric probabilities in Eq.~(\ref{eq:kernel}) for $k=25,50,\ldots,2000$, $v=k$, $n=k^2$, and $t=0.04$. The two curves correspond to a fixed number of losses and an equal mixture of two different loss counts. At $k=2000$ the respective acceptance probabilities are $0.995017$ and $0.500021$. The curves show acceptance only. Within Eq.~(\ref{eq:interval}) the joint learning probabilities have the same respective limits by Theorem~\ref{thm:main}.}
\label{fig:memory}
\end{figure}

For each position and each question pair, the \emph{entire distribution of the two answers} is the same in the two implementations. Nevertheless, at a tolerance of $4\%$ the first passes with probability approaching one and the second with probability approaching one half. In the latter case, adding more examples cannot raise the limiting joint success probability above one half. Figure~\ref{fig:memory} gives the finite probabilities. One can likewise choose $N$ losses with probability $h/N$ and zero otherwise, retaining the same single-round distribution and giving $\acc=1-h/N$.

\subsection{A necessary and sufficient condition}

Completeness refers to the probability that a specified implementation passes the test. To characterize it, consider the actual losses before choosing the test positions. Let $\mathcal F_i$ contain the questions and both answers up to game $i$ in time order. Define
\begin{eqnarray}
 L_N&=&\frac1N\sum_{i=1}^N Z_i, \nonumber \\
 Q_N&=&\frac1N\sum_{i=1}^N p_i, \nonumber \\
 p_i&=&\Exp[Z_i\mid\mathcal F_{i-1}].
 \label{eq:loss}
\end{eqnarray}
The history is used for the analysis only. Neither $L_N$ nor $Q_N$ is disclosed. The value of $Q_N$ can vary from run to run, even though $\Exp Q_N=\Exp L_N$.

\begin{theorem}[Completeness with memory]\label{thm:complete}
Let $k\to\infty$ and $k/N\to0$. Take $Y_N=L_N$ or $Y_N=Q_N$. If $t_n\to u\in(0,1/2)$, then
\begin{eqnarray}
 \acc\to1 \Longleftrightarrow  \sqrt{k}(t_n-Y_N)\ip+\infty .
 \label{eq:complete}
\end{eqnarray}
For the exact tolerance $t_n=0$ the criterion is $kY_N\ip0$. Here, $\ip$ denotes convergence in probability. In the setting of Theorem~\ref{thm:main} each criterion is necessary and sufficient for $\PJ\to1$ in its respective case.
\end{theorem}

\begin{proof}[Proof sketch]
At a given total loss count the sampling distribution is known exactly. Near a positive tolerance, the fluctuation in the sampled fraction is of order $1/\sqrt{k}$. At zero tolerance one has to avoid every loss. Martingale differences relate the observed count to the sum of the conditional loss probabilities. Appendix~\ref{app:complete} proves both assertions, including the case of a cutoff approaching zero.
\end{proof}

For instance, if $L_N=u-c/\sqrt{k}+o_{\rm p}(1/\sqrt{k})$ at a fixed $t=u>0$, the limiting acceptance probability is $\Phi(c/\sqrt{u(1-u)})$, with $\Phi$ the standard normal distribution function. Here, $o_{\rm p}(a_n)/a_n$ converges in probability to zero. A mean loss just below the prescribed tolerance may therefore have little bearing on whether the procedure will finish reliably.

\begin{proposition}[Finite probability of abort]\label{prop:abort}
Put $x=(\ell+1)/k$. For $0\leq a<x$, either choice of $Y_N$ in Theorem~\ref{thm:complete} satisfies
\begin{eqnarray}
 1-\acc\leq\Pr(Y_N>a)+e^{-k\kl(x\Vert a)},
 \label{eq:tail}
\end{eqnarray}
where $\kl(x\Vert a)=x\ln(x/a)+(1-x)\ln[(1-x)/(1-a)]$ with the usual limiting values.
\end{proposition}

\begin{proof}[Proof sketch]
For $L_N$, count marked positions in a sample without replacement. For $Q_N$, stop including losses just before the accumulated conditional probabilities would exceed $Na$. The factorial moments of the truncated count bound those of the sampled count. Appendix~\ref{app:complete} proves Eq.~(\ref{eq:tail}) without conditioning earlier rounds on a future event.
\end{proof}

As an illustration, suppose $Q_N\leq u$ except with probability $\delta_n\to0$. Setting $t_n=u+\sqrt{\ln k/k}$ for sufficiently large $k$ gives $1-\acc\leq\delta_n+k^{-2}$ by Eq.~(\ref{eq:tail}). The entropy estimate uses the actual $t_n$ in every block. Since $t_n\to u$, this choice preserves each fixed interior rate in Eq.~(\ref{eq:interval}). For the general criterion for choosing such a tolerance see Appendix~\ref{app:complete}.

\section{Discussion}\label{sec:discussion}

We asked whether a concept holder can use experimentally observed quantum correlations to determine how many examples to supply so that an authorized learner acquires the ability to predict a classical rule while an eavesdropper fails to do so. We formulated this question within the framework of PAC learning, applying the same standard of predictive accuracy to both parties. In our protocol, the concept holder and the learner use the outcomes of a magic square game to communicate the labels. Each disagreement on a retained pair produces one erroneous label for the learner, while the monogamy of quantum correlations restricts the information available to the eavesdropper. A key observation in our analysis is that, for a family of orthogonal Boolean functions, any sufficiently accurate prediction rule narrows the possible targets to a short list. This allowed us to bound the probability of successful learning even for an eavesdropper who retains quantum information throughout the public exchange. We derived finite-sample bounds for both parties and identified a range of sample sizes over which their learning probabilities separate as the family of possible targets grows. We further established the conditions under which this separation persists for devices with memory.

Consider a concept holder who has one more example to give. If the learner has already identified the rule, the example adds nothing to the learner's predictive ability. For an eavesdropping learner still deciding between two possible rules, however, the very same example could be decisive. Our results give a quantitative meaning to this seemingly simple observation. Perhaps the most intriguing finding is that the information advantage guaranteed to the learner for a single unbiased label reappears as the width of the certified interval, measured in target bits per training label. A quantity that, by itself, cannot establish the security of learning thus acquires a direct operational meaning. It measures the latitude available to the concept holder in choosing a sample budget that separates the learning outcomes of the two parties.

These findings bring the ability to generalize within the scope of device-independent certification. They suggest a design principle for quantum secure machine learning in which the sample budget, the desired predictive accuracy, and the quality of the communication link are considered together. Developing this principle into practical protocols for secure remote learning offers a promising direction for quantum networks and, ultimately, the quantum internet, where distributed entanglement could help govern who acquires the knowledge conveyed through a learning process.

\appendix

\section{A weighted magic square inequality}\label{app:cert}

\subsection{Measurements and the two correlations}

\begin{proof}[Proof of the correlation bound in Theorem~\ref{thm:game}]
For fixed questions $u,v$, denote Alice's intersection bit by $A$, Bob's by $B$, and a guess made by Eve by $e$. Eve may select any binary measurement on her register for each $(u,v)$. In the three-party game of Ref.~\cite{CT2025}, the event that contributes to a win is $A=B=e$. Here, a correct guess also contributes on $A=e\ne B$. We keep track of both correlations.

One can dilate all the measurements at one site using the same embedding. In fact, for a given setting let $\{\hat{M}_i\}_{i=1}^r$ be the effects, padding the shorter lists with zeros. Write $\hat{V}$ for the column with entries $\sqrt{\hat{M}_i}$. Then $\hat{V}^\dagger\hat{V}=\hat{\mathds{1}}$. On the direct sum of the original space and $r$ copies of that space define
\begin{eqnarray}
\hat{U}=\begin{pmatrix}
0&\hat{V}^\dagger\\
\hat{V}&\hat{\mathds{1}}-\hat{V}\hat{V}^\dagger
\end{pmatrix}.
\end{eqnarray}
Direct multiplication gives $\hat{U}^\dagger=\hat{U}$ and $\hat{U}^2=\hat{\mathds{1}}$. Embed the initial state in coordinate zero. Conjugate the coordinate projections by $\hat{U}$, assigning the extra coordinate zero to any one legal outcome. Since $\hat{U}$ maps an embedded vector $\ket{\psi}$ to $(0,\hat{V}\ket{\psi})$, the compressed projections are precisely $\hat{M}_i$. The embedding is independent of the setting. Performing this construction at each site preserves the joint distribution for every choice of local settings.

Weight the outcome projections by $(-1)^b$ for a bit $b$. The resulting observables $\hat{A}_{uv},\hat{B}_{uv},\hat{E}_{uv}$ are Hermitian and square to the identity. Each row of Alice's square is obtained from one measurement, as is each column of Bob's. Hence, signs within one such row or column commute and satisfy
\begin{eqnarray}
\prod_v\hat{A}_{uv}=\hat{\mathds{1}},
\quad
\prod_u\hat{B}_{uv}=-\hat{\mathds{1}}.
\label{eq:msparity}
\end{eqnarray}
Observables at different sites commute. We impose no commutation relations on distinct settings of a given party. For the fixed guessing strategy, let $p'_g=\Pr(e=A)$. For uniform independent questions,
\begin{eqnarray}
t_{AB}&=&2p-1=\frac{1}{9}\sum_{u,v}\langle\hat{A}_{uv}\hat{B}_{uv}\rangle,\nonumber\\
t'_{AE}&=&2p'_g-1=\frac{1}{9}\sum_{u,v}\langle\hat{A}_{uv}\hat{E}_{uv}\rangle.
\label{eq:mscor}
\end{eqnarray}

\subsection{Integer certificate}

A word $w$ in the signs denotes a product $\hat{W}$. Let $x_w$ be the real part of $\langle\hat{W}\rangle$, averaged over the 36 simultaneous relabelings of rows and columns at all three sites. In particular, $x_{\emptyset}=1$, $x_{w^\dagger}=x_w$, and $|x_w|\leq1$ by unitarity. The symmetry average maps the two correlations in Eq.~(\ref{eq:mscor}) to the moments of $\hat{A}_{00}\hat{B}_{00}$ and $\hat{A}_{00}\hat{E}_{00}$, respectively. For any list of words, the matrix
\begin{eqnarray}
G_{ij}=x_{w_i^\dagger w_j}
\end{eqnarray}
is real positive semidefinite. Indeed, for real coefficients $c_i$ its quadratic form is the averaged expectation of $\hat{K}^\dagger\hat{K}$ with $\hat{K}=\sum_i c_i\hat{W}_i$. We use this moment condition~\cite{NPA2008} on three finite lists.

Number the cells by $3u+v$, starting at zero. Each word is a triple of local lists in the order Alice, Bob, and Eve. Construct the following set.
\begin{enumerate}
\item Include the empty word, every letter, and every product of two letters. Reduce products using Eq.~(\ref{eq:msparity}) and the squares of the signs, keeping the unsigned word in the list.
\item Include every product containing one letter per party.
\item For two ordered Alice letters from different rows, add a Bob or Eve letter at either of the two cell indices. Include the corresponding products starting with two ordered Bob letters from different columns and adding an Alice or Eve letter.
\end{enumerate}
Delete repetitions and sort the triples lexicographically, retaining the order within each local list. Give the nine cells the respective integers $(1,2,3,4,8,12,5,10,15)$. For each word form the bitwise XOR of these integers over its letters, assigning zero to the empty word. Keeping words of values $b=0,1,6$ separately gives lists of sizes $64,120,78$. These choices select three moment matrices $G_b$.

To see the origin of this grouping, consider changing the signs at the same cells for all three parties. Such a change preserves both correlations. The row and column parities are also preserved if each line has an even number of sign changes. The four changes in the upper left $2\times 2$ subarray may be chosen freely and determine the other five. In binary notation the nine integers above specify exactly which of these four changes enter each cell. The XOR of a word thus determines its sign under each of the 16 transformations. This symmetry is useful in searching for a certificate. We use only positivity on the selected lists and need no assumption that cross terms between lists vanish.

For any three lower triangular integer matrices $L_b$ of the respective sizes and $D=10^9$, expand the weighted objective and three nonnegative quadratic forms as follows.
\begin{eqnarray}
&&D^2\left(t'_{AE}+\frac{9}{2}t_{AB}\right) + \sum_b\tr(L_b^{\mathsf T}L_bG_b) \nonumber \\
&&\hspace{2em}=r_{\emptyset}+\sum_{w\ne\emptyset} r_w x_w.
\label{eq:mscert}
\end{eqnarray}
Here are the steps for reproducing all coefficients. To form entry $(i,j)$, reverse each local list of $w_i$ and append the corresponding list of $w_j$. Cancel adjacent identical signs. In Alice's row replace two distinct adjacent signs by the third, and in Bob's column by the negative of the third. These rules follow from Eq.~(\ref{eq:msparity}). Retain the total sign $s_{ij}$. Relabel rows and columns in order of first appearance, scanning all three local lists with the same relabeling. Do the same for the adjoint and keep the lexicographically smaller triple. This yields a representative $w(i,j)$ of the real moment. Thus, each ordered pair contributes
\begin{eqnarray}
s_{ij}\sum_k(L_b)_{ki}(L_b)_{kj}
\end{eqnarray}
to $r_{w(i,j)}$. Finally add $D^2$ and $9D^2/2$ to the coefficients of the moments of $\hat{A}_{00}\hat{E}_{00}$ and $\hat{A}_{00}\hat{B}_{00}$, respectively.

We give a finite construction of the integers so that the check can be made from the word lists alone. Collect the $949$ distinct nonempty representatives in a vector of variables $x$, and write
\begin{eqnarray}
 G_b(x)&=&I+\sum_j x_j S_{bj},\nonumber\\
 c^{\mathsf T}x&=& t'_{AE}+(9/2)t_{AB}.
 \label{eq:msbasis}
\end{eqnarray}
Here $I$ is an ordinary identity matrix. The entries of $S_{bj}$ are zero except for the signs of the pairs with representative $j$. There are $66$, $855$, and $288$ nonempty representatives in the individual lists, respectively, with some common to several lists. In $c$ only the two coefficients specified above are nonzero.

To construct the factors, start at $x=0$. For $a=0,\ldots,22$ put $\mu=2^{-a}$ and carry $x$ over from one stage to the next. At each step evaluate the following quantities at the current $x$.
\begin{eqnarray}
 W_b&=&\mu G_b(x)^{-1},\nonumber\\
 f_j&=&c_j+\sum_b\tr(W_b S_{bj}),\nonumber\\
 K_{ij}&=&\sum_b\tr(W_b S_{bi}W_b S_{bj}).
 \label{eq:msstep}
\end{eqnarray}
Solve $K d=\mu f$ and replace $x$ by $x+\lambda d$. Take four steps at each stage $a=0,\ldots,5$, ten at $a=6,\ldots,12$, six at $a=13,\ldots,17$, and four at $a=18,\ldots,22$. Take $\lambda=1$ except on the first step of each stage $a\geq6$, where $\lambda=1/2$ for $a\notin\{10,11\}$ and $\lambda=1/4$ for $a\in\{10,11\}$. These are damped Newton steps for $c^{\mathsf T}x+\mu\sum_b\ln\det G_b(x)$. They serve only to find small residuals. In particular, the auxiliary $x$ need not describe a physical state.

After these 144 steps factor $G_b(x)=P_bP_b^{\mathsf T}$ with $P_b$ lower triangular and positive on the diagonal. Round each entry of $D P_b^{-1}/2048$ to the nearest integer to obtain $L_b$. This choice gives $L_b^{\mathsf T}L_b/D^2$ close to $W_b$ at the final stage. As checks, $c^{\mathsf T}x\simeq4.64233932$ and each first diagonal entry of $L_b$ is $488281$.

We used double precision up to rounding. The remaining check uses only integer arithmetic. Starting with $r_{\emptyset}=0$ and the nonconstant coefficients $D^2c$, accumulate the signed column products above for all $24\,580$ ordered pairs. We report the integer comparisons with slack since differences in floating-point arithmetic can alter individual rounded entries. In the order $b=0,1,6$ the sums of squares of the entries of $L_b$, divided by $D^2$, are approximately $0.0117222$, $4.1108344$, and $0.5198453$. The bounds used in the proof are
\begin{eqnarray}
r_{\emptyset} < 4\,642\,403\cdot10^{12}, \quad \sum_{w\ne\emptyset}|r_w| < 10^{12}.
 \label{eq:mscheck}
\end{eqnarray}
Each trace in Eq.~(\ref{eq:mscert}) is nonnegative for every physical moment matrix. Using $|x_w|\leq1$ for these physical moments gives
\begin{eqnarray}
 t'_{AE}+\frac{9}{2}t_{AB}
 &\leq&\frac{r_{\emptyset}+\sum_{w\ne\emptyset}|r_w|}{D^2}\nonumber\\
 &<&4.642404<1857/400 .
\end{eqnarray}
The conclusion depends only on the integer inequalities in Eq.~(\ref{eq:mscheck}). No estimate of the convergence rate or of an optimum is required. Taking the supremum over Eve's measurements and using $p=1-z$ gives
\begin{eqnarray}
2p_g-1\leq \Tb(z)\equiv\min\{1,57/400+9z\}.
\label{eq:mst}
\end{eqnarray}
\end{proof}

\subsection{Realization of a low loss probability}

For completeness, consider the following choice of the Peres--Mermin square~\cite{Peres1990,Mermin1990}. Here, $\hat{I}=\hat{\mathds{1}}$ on a qubit and juxtaposition within an entry denotes the tensor product.
\begin{eqnarray}
\begin{pmatrix}
-\hat{X}\hat{I}&-\hat{I}\hat{X}&\hat{X}\hat{X}\\
 \hat{I}\hat{Z}& \hat{Z}\hat{I}&\hat{Z}\hat{Z}\\
 \hat{X}\hat{Z}& \hat{Z}\hat{X}&\hat{Y}\hat{Y}
\end{pmatrix}.
\end{eqnarray}
The Pauli multiplication rules give commuting observables in every row and column and the products in Eq.~(\ref{eq:msparity}). Alice measures one row and Bob the transposes of one column on their respective halves of $\ket{\Phi_4}=\frac12\sum_{i=0}^3\ket{i}\ket{i}$. For every cell $\hat{P}$,
$(\hat{P}\otimes\hat{P}^{\mathsf T})\ket{\Phi_4}=\ket{\Phi_4}$
by $\hat{P}^2=\hat{\mathds{1}}$. Hence, the intersection bits agree with certainty. With probability $3z/2$ Bob can flip a uniformly random pair of his three output bits. The column parity is unchanged and the intersection bit flips with probability $z$ for $0\leq z\leq2/3$.

\section{Information in a single label}\label{app:bit}

\begin{proof}[Completion of the proof of Theorem~\ref{thm:game}]
Let $F=UVE$ contain both questions and Eve's quantum register. The two subnormalized states $\hat{\tau}_a$ on $F$ are the diagonal blocks of the joint state
\begin{eqnarray}
\hat{\rho}_{AF}=\sum_{a=0}^1\ketbra{a}{a}\otimes\hat{\tau}_a.
\end{eqnarray}
For a label independent of the game resource, let $\hat{\sigma}_y$ denote the output on $MF$ when $Y=y$. The rule $M=Y\oplus A$ gives, in the order $M=0,1$,
\begin{eqnarray}
\hat{\sigma}_0=\hat{\tau}_0\oplus\hat{\tau}_1,
\quad
\hat{\sigma}_1=\hat{\tau}_1\oplus\hat{\tau}_0.
\end{eqnarray}
Write $T(\hat{\rho},\hat{\sigma})=\norm{\hat{\rho}-\hat{\sigma}}_1/2$. Maximizing the probability of guessing $A$ gives
\begin{eqnarray}
p_g&=&\tr\hat{\tau}_1+
\max_{0\leq\hat{P}\leq\hat{\mathds{1}}}
\tr[\hat{P}(\hat{\tau}_0-\hat{\tau}_1)]\nonumber\\
&=&\frac12(1+\norm{\hat{\tau}_0-\hat{\tau}_1}_1).
\end{eqnarray}
Indeed, the projector onto the positive spectral subspace achieves the maximum and $\tr(\hat{\tau}_0+\hat{\tau}_1)=1$. The projector can be taken block diagonal in $U,V$. Consequently,
\begin{eqnarray}
T(\hat{\sigma}_0,\hat{\sigma}_1)
=\norm{\hat{\tau}_0-\hat{\tau}_1}_1=2p_g-1.
\label{eq:mstgame}
\end{eqnarray}
The raw bit need not be fair.

For clarity, we give the binary case of the Holevo information estimate of Audenaert~\cite{Audenaert2014}. Let $\hat{\mu}_s=(1-s)\hat{\rho}+s\hat{\sigma}$ for two density operators and $0<s<1$, restricting all operators to $\supp(\hat{\rho}+\hat{\sigma})$. Write $D_{\rm bit}(\hat{\rho}\Vert\hat{\mu}_s)$ for the usual relative entropy with logarithms to base two. On this support define
\begin{eqnarray}
\hat{\mathcal L}_{\hat{\mu}}(\hat{C})=\int_0^\infty \hat{R}_r\hat{C}\hat{R}_r\,dr,
\quad
\hat{R}_r = (\hat{\mu}+r\hat{\mathds{1}})^{-1}.
\end{eqnarray}
This map is positive and self-adjoint for the trace pairing. Diagonalizing $\hat{\mu}$ gives $\hat{\mathcal L}_{\hat{\mu}}(\hat{\mu})=\hat{\mathds{1}}$. Differentiation of the integral for the logarithm gives $d\ln\hat{\mu}_s/ds=\hat{\mathcal L}_{\hat{\mu}_s}(\hat{\sigma}-\hat{\rho})$. Hence,
\begin{eqnarray}
(\ln 2)\frac{d}{ds}D_{\rm bit}(\hat{\rho}\Vert\hat{\mu}_s) = \tr[\hat{\mathcal L}_{\hat{\mu}_s}(\hat{\rho})(\hat{\rho}-\hat{\sigma})] \leq \frac{T(\hat{\rho},\hat{\sigma})}{1-s}.
\end{eqnarray}
The last step follows from $\hat{\rho}\leq\hat{\mu}_s/(1-s)$ and the trace of the positive part of $\hat{\rho}-\hat{\sigma}$. By nonnegativity of relative entropy and operator monotonicity of the logarithm, $0\leq D_{\rm bit}(\hat{\rho}\Vert\hat{\mu}_s)\leq-\log_2(1-s)$, adding a positive multiple of the identity before taking the logarithm and then letting it tend to zero if necessary. Integration from $s=0$ therefore yields
\begin{eqnarray}
D_{\rm bit}(\hat{\rho}\Vert\hat{\mu}_s)
\leq -T(\hat{\rho},\hat{\sigma})\log_2(1-s).
\end{eqnarray}
Apply this inequality first with $\hat{\rho}=\hat{\sigma}_0$, $\hat{\sigma}=\hat{\sigma}_1$, $s=\pi=\Pr(Y=1)$, and then with the states interchanged and $s=1-\pi$. The weighted sum of these relative entropies is the Holevo information. Using Eqs.~(\ref{eq:mst}) and (\ref{eq:mstgame}), we obtain
\begin{eqnarray}
\chi(Y;MF) \leq h_2(\pi)(2p_g-1) \leq h_2(\pi)\Tb(z).
\label{eq:msprior}
\end{eqnarray}
The endpoint priors follow directly. Bob sees $Y$ flipped by an independent bit of mean $z$, giving
\begin{eqnarray}
I(Y;\widetilde Y)=h_2(z+(1-2z)\pi)-h_2(z).
\label{eq:msbob}
\end{eqnarray}

For an auxiliary independent fair $Y$, $M$ is uniform and independent of $F$, while $H(M\mid YF)=H(A\mid F)$. Thus,
\begin{eqnarray}
&& \chi(Y;MF) = I(Y;MF)=1-H(A\mid F),\nonumber\\
&& H(A\mid F) \geq 1-(2p_g-1) \geq 1-\Tb(z)\geq g(z).
\label{eq:msge}
\end{eqnarray}
The last two lines refer to the original game. We can consequently use this bound without generating a fair label in the protocol. Equations~(\ref{eq:msbob}) and (\ref{eq:msge}) give the claimed information advantage for $\pi=1/2$.
\end{proof}

The function $g(z)-h_2(z)$ decreases strictly on $[0,1/2]$, since its derivative in the interior is $-9-\log_2[(1-z)/z]$. It changes sign once. To check the zero, take $N_0=10^5$ and $z=j/N_0$. Multiplying by $N_0$ and exponentiating in base two reduces the sign test to that of
\begin{eqnarray}
2^{343N_0/400-9j}j^j(N_0-j)^{N_0-j}-N_0^{N_0}.
\end{eqnarray}
The integer is positive at $j=5923$ and negative at $j=5924$.

If $(X,Y)$ is jointly independent of the game and $X$ is public, one must use $\pi_x=\Pr(Y=1\mid X=x)$ in Eqs.~(\ref{eq:msprior}) and (\ref{eq:msbob}) before averaging over $x$. Even for a fair marginal, both conditional information quantities vanish for a fixed known function $Y=c(X)$. In the learning problem the same unknown index is used in all rows. A sum of independent fair-label advantages would therefore have no justification.

\section{Entropy accumulation and the public test record}\label{app:geat}

The test positions are chosen after all the answers have been recorded.
We first calculate the entropy in an auxiliary experiment in which the
number of tests is random. The physical experiment will be recovered by
a single conditioning on the scores. We use the construction of
Cervero-Mart\'in and Tomamichel~\cite{CT2025}, in particular their
Eqs.~(112)--(118), and the generalised entropy accumulation theorem
(GEAT) of Metger \emph{et al.}~\cite{GEAT}.

We use the following convention~\cite{Konig2009,Tomamichel2016}. For a bipartite state $\hat{\rho}_{AB}$, $H_{\min}(A\mid B)$ is the supremum of the real $h$ such that $\hat{\rho}_{AB}\leq 2^{-h}\Id_A\otimes\hat{\tau}_B$ for a normalized density operator $\hat{\tau}_B$. Smoothing maximizes this entropy over subnormalized states within purified distance $\epss$. For a normalized $\hat{\rho}$ and a subnormalized $\hat{\sigma}$ this distance is $(1-\norm{\sqrt{\hat{\rho}}\sqrt{\hat{\sigma}}}_1^2)^{1/2}$. In the classical case for $A$, the unsmoothed value is $-\log_2 P_{\rm guess}(A\mid B)$.

\subsection{The channels and the score}

Write $A_i^{\rm raw},B_i^{\rm raw}$ for the intersection bits in
chronological order. The two devices have a joint memory $D_i$ after
round $i$, including their local records. Let $E_0$ be Eve's initial
system. Eve can keep it until all public communication is over, since
there is no feedback from her to the devices. In each round we append
a fresh flag $T_i$ with $\Pr(T_i=1)=\gamma=k/N$, independently of
everything else. Neither device receives this flag. Define
\begin{eqnarray}
 W_i&=&(A_i^{\rm raw},T_iB_i^{\rm raw}),\quad
 E_i=E_0U^iV^iT^i,\nonumber\\
 C_i&=&\begin{cases}
 \perp,&T_i=0,\\
 1-Z_i,&T_i=1,
 \end{cases}\quad Z_i=A_i^{\rm raw}\oplus B_i^{\rm raw}.
 \label{eq:geat-registers}
\end{eqnarray}
The bit $T_iB_i^{\rm raw}$ is zero on the untested rounds. This
replacement concerns only the marginal used for Eve's entropy bound.
Bob keeps all of his bits. Computing an intersection from classical
records at this stage is legitimate because its value cannot affect
the subsequent operation of either device.

Let $\hat{\mathcal M}_i$ denote the channel from $D_{i-1}E_{i-1}$ to
$D_i E_i W_i C_i$. It samples $U_i,V_i,T_i$, applies the two local
instruments for the questions $U_i,V_i$, and computes
Eq.~(\ref{eq:geat-registers}). Summing over all outcomes gives a
trace preserving operation on the joint memory for each question pair.
Consequently, as an identity of channels,
\begin{eqnarray}
 \tr_{D_iW_i C_i}\circ\hat{\mathcal M}_i
 &=&\hat{\mathcal R}_i\circ\tr_{D_{i-1}},
 \label{eq:geat-ns}
\end{eqnarray}
where $\hat{\mathcal R}_i$ preserves $E_{i-1}$ and appends the
independent triple $(U_i,V_i,T_i)$. This is the non-signalling
condition, including for inputs entangled with a reference system.

Equation~(4.2) of Ref.~\cite{GEAT} requires two score reconstructions. Put $\hat{\mathcal M}'_i=\tr_{C_i}\circ
\hat{\mathcal M}_i$. The projectors $\ketbra{ab}{ab}$ on $W_i$ and
$\ketbra{t'}{t'}$ on the flag in $E_i$ read the two classical records
without disturbing them. For $t'=0$ append $\perp$, and for $t'=1$
append $1-(a\oplus b)$. Denote this map by $\hat{\mathcal T}_i$.
Since all flags persist in $E_N$, these same projectors taken over
the full block define a map $\hat{\mathcal T}$ on $W^NE_N$. Thus,
\begin{eqnarray}
&& \hat{\mathcal M}_i = \hat{\mathcal T}_i\circ\hat{\mathcal M}'_i,  \nonumber\\
&& \hat{\mathcal M}_N\circ\cdots\circ\hat{\mathcal M}_1 = \hat{\mathcal T}\circ\hat{\mathcal M}'_N\circ\cdots\circ \hat{\mathcal M}'_1,
\end{eqnarray}
where maps act as the identity on untouched systems.

\subsection{Entropy for arbitrary inputs to a round}

Take any state on $D_{i-1}E_{i-1}F'$ with an arbitrary reference
$F'$. After the new device memories are traced out, the adjoints of
the local instruments applied to the identity give local measurement
effects. Theorem~\ref{thm:game} therefore applies with
$F_i=U_iV_iE_{i-1}F'$ as the available information. Denote the loss
probability on this input by $z$. In particular,
\begin{eqnarray}
 H(A_i^{\rm raw}\mid F_i)
 &\geq&1-\big[2P_{\rm guess}(A_i^{\rm raw}\mid F_i)-1\big]
 \nonumber\\
 &\geq&g(z)=343/400-9z.
 \label{eq:geat-one}
\end{eqnarray}
Here we used Eqs.~(\ref{eq:mstgame})--(\ref{eq:msge}) of
Appendix~\ref{app:bit} for this particular input to the round.
The auxiliary fair bit used in that argument introduces no assumption
on the learning labels.

The second component of $W_i$ is classical, so its conditional
entropy given the first component and $E_iF'$ is nonnegative.
Independence of the current flag then gives
\begin{eqnarray}
 H(W_i\mid E_iF') \geq H(A_i^{\rm raw}\mid E_iF') = H(A_i^{\rm raw}\mid F_i).
\end{eqnarray}
For the distribution $P$ of $C_i$, $P(0)=\gamma z$.
Hence, the affine function
\begin{eqnarray}
 f(P)=343/400-(9/\gamma)P(0)
 \label{eq:geat-trade}
\end{eqnarray}
lower bounds the conditional entropy for every attainable $P$ and
every extension of the input. This is precisely the min-tradeoff
condition in Definition~4.2 of Ref.~\cite{GEAT}. Evaluated at point
masses, $f$ takes two values differing by $9/\gamma$. The variance
under $P$ is $(9/\gamma)^2P(0)[1-P(0)]$. As $P(0)\leq\gamma$
for every attainable distribution, the two quantities entering the
GEAT obey
\begin{eqnarray}
 {\rm Var}(f)\leq81/\gamma,
 \quad
 {\rm Max}(f)-{\rm Min}_{\Sigma}(f)\leq9 .
\end{eqnarray}
Here the maximum is over the whole simplex and the minimum is
restricted to attainable distributions. The distinction matters when
the test fraction tends to zero.

\subsection{Conditioning on the number of tests and acceptance}

Let $\Omega'$ require exactly $k$ scores different from $\perp$ and
at most $\ell=\lfloor kt\rfloor$ scores equal to zero. The flags
are independent of the classical and quantum game records. Given their
sum, the test set is uniform, and independent random orderings within
the test and retained sets implement the public permutation. Thus, if
$p_{\rm acc}\geq p_\star>0$,
\begin{eqnarray}
 \Pr(\Omega')&=&\binom Nk\gamma^k(1-\gamma)^{N-k}p_{\rm acc}
 \nonumber\\
 &\geq&p_\star/(N+1)=:p_0.
 \label{eq:geat-cost}
\end{eqnarray}
The ratio of successive binomial masses crosses unity at the mode
$k$ for $\gamma=k/N$, so this mass is at least $1/(N+1)$.
For every accepted score string the frequency of score zero is at
most $\ell/N\leq\gamma t$. Equation~(\ref{eq:geat-trade})
therefore gives $f({\rm freq}(C^N))\geq g(t)$.

Choose $1<\alpha<3/2$ and $0<\varepsilon_{\rm s}<1$. We use the
following upper bounds on the correction terms,
\begin{eqnarray}
 w&=&\frac{\alpha-1}{2-\alpha},\qquad
 V=\log_2 33+\sqrt{2+81/\gamma},\nonumber\\
 K&=&\frac{(2-\alpha)^3 2^{13w}\ln^3(2^{13}+{\rm e}^2)}
 {6(3-2\alpha)^3\ln 2},\label{eq:geat-K}\\
 \Delta&=&Nw\frac{\ln 2}{2}V^2+Nw^2K\nonumber\\
 &&{}+\frac{1-2\log_2\varepsilon_{\rm s}+\alpha\log_2(1/p_0)}
 {\alpha-1}.
 \label{eq:geat-delta}
\end{eqnarray}
Indeed $\dim W_i=4$, so $2(\dim W_i)^2+1=33$ and
$2\log_2\dim W_i+9=13$. The smoothing term is bounded using
$1-\sqrt{1-\varepsilon_{\rm s}^2}\geq\varepsilon_{\rm s}^2/2$.
Substitution in Theorem~4.3, Eq.~(4.4) of Ref.~\cite{GEAT}, yields
\begin{eqnarray}
 H_{\min}^{\varepsilon_{\rm s}}(W^N\mid E_N)_{\hat{\rho}\mid\Omega'}
 \geq Ng(t)-\Delta=:h .
 \label{eq:geat-pre}
\end{eqnarray}
This state is normalized after conditioning. Equation~(\ref{eq:geat-cost})
accounts for both the fixed test count and the possibility of abort.

\subsection{The public test record}

We now remove the opened bits from the entropy output and make them
available to Eve. In the purified distance convention for smoothing~\cite{Tomamichel2016},
Eq.~(\ref{eq:geat-pre}) gives a subnormalized state
$\widetilde{\hat{\rho}}$ within distance $\varepsilon_{\rm s}$ of
the conditional marginal and a density operator $\hat{\tau}$ such that
\begin{eqnarray}
 \widetilde{\hat{\rho}}_{W^N E_N}
 \leq 2^{-h}\hat{\mathds{1}}_{W^N}\otimes\hat{\tau}_{E_N}.
 \label{eq:geat-dom}
\end{eqnarray}
One can first take any smaller $h$ and pass to the limit. Dephase the
two sides on $W^N$ and on $b=(U^N,V^N,T^N)$. Project the witness onto
the classical blocks satisfying $\Omega'$ and the dummy bit constraints,
without renormalizing. These operations leave the true conditional
marginal unchanged. Purified distance contracts under these completely
positive trace nonincreasing maps, and the dephased upper bound in
Eq.~(\ref{eq:geat-dom}) commutes with the projector. Hence, it still
dominates the projected witness.

For fixed admissible $b$, each such block corresponds uniquely to a
retained string $a$ of length $m$ and a test record $s$ consisting of
the $k$ opened pairs in chronological order. The $k$ Alice bits together
with at most $\ell$ disagreement positions determine the entire record.
The number of allowed records is
\begin{eqnarray}
 L_{\rm test}=2^k\sum_{j=0}^{\ell}\binom{k}{j}, \quad \Lambda=\log_2 L_{\rm test}.
 \label{eq:geat-lambda}
\end{eqnarray}
Let $\hat{\tau}_b$ denote the block on $E_0$ indexed by $b$ after dephasing the classical register. Then
\begin{eqnarray}
 \widetilde{\hat{\rho}}_{a,s,b}
 &\leq&2^{-h}\hat{\tau}_b
 =2^{-h+\Lambda}\hat{\sigma}_{b,s},\nonumber\\
 \hat{\sigma}_{b,s}&=&\hat{\tau}_b/L_{\rm test}.
\end{eqnarray}
Summing the traces of $\hat{\sigma}_{b,s}$ over $b,s$ gives at most
one. Any trace deficit may be filled by a positive operator. Appending
independent uniform orderings within the two sets and permuting the
strings accordingly preserves this inequality and the distance bound.
This recovers exactly the physical state before label transmission.
With $Q$ containing $E_0$, the questions, permutation, acceptance and
opened pairs, it follows that
\begin{eqnarray}
 H_{\min}^{\varepsilon_{\rm s}}(A^m\mid Q)_{\hat{\rho}\mid\Omega}
 \geq Ng(t)-\Delta-\Lambda=H_* .
 \label{eq:geat-output}
\end{eqnarray}
Thus, one deduction $\Lambda$ covers both removal and disclosure of the
test pairs. The bound holds for the state containing the public record
on acceptance. It makes no pointwise claim for each possible record.

\subsection{Check using the original entropy accumulation framework}

The isolation assumption permits a second derivation. Assign
$L_i=(U_i,V_i,T_i)$ to the side output of round $i$ and keep $E_0$
as an external system. In the unconditioned experiment,
\begin{eqnarray}
 \hat{\rho}_{W^{i-1} L^i E_0}
 =\hat{\rho}_{W^{i-1} L^{i-1} E_0}\otimes\hat{\rho}_{L_i}.
\end{eqnarray}
Indeed tracing out the current private registers and all later
outputs leaves the freshly sampled triple independent of the past.
Hence, $I(W^{i-1}:L_i\mid L^{i-1}E_0)=0$. The score is read locally
from $W_i L_i$, and Eq.~(\ref{eq:geat-one}) holds for the reference
system in Definition~V.1 of Ref.~\cite{EAT2}. With $s=\alpha-1$,
Proposition~V.3 and Eq.~(38) there give Eq.~(\ref{eq:geat-pre})
with $w$ replaced by $s$ and $K$ replaced by
\begin{eqnarray}
 K_{\rm EAT}=\frac{2^{13s}\ln^3(2^{13}+{\rm e}^2)}
 {6(1-s)^3\ln 2}.
\end{eqnarray}
For the strict threshold in that proposition one can approach $g(t)$
from below. Since $s\leq w$ and $(1-s)^2\geq1-2s>0$, we have
$K_{\rm EAT}\leq K$. This gives the same conservative estimate
in Eq.~(\ref{eq:geat-output}). In both derivations the channel
conditions are verified before selecting accepted runs.

\section{Learning from the retained examples}\label{app:learning}

\subsection{From mask entropy to a list of indices}

\begin{proof}[Proof of Lemma~\ref{lem:mask}]
We first write the state before any message has been sent. By the assumed independence,
\begin{eqnarray}
 \hat{\rho}_{J C A^m Q}
  =\frac{\Id_J}{d}\otimes\hat{\rho}_C\otimes\hat{\rho}_{A^mQ}.
 \label{eq:indep}
\end{eqnarray}
Fix a matrix $c$ in the support of $C$ and denote its columns by $c_j$. Conditioning on this particular matrix leaves the last factor unchanged. Take a smoothing witness for that factor, using the convention of Appendix~\ref{app:geat}. Dephasing its mask register preserves feasibility since the true mask is classical. Its diagonal blocks $\widetilde{\hat{\rho}}_a$ obey
\begin{eqnarray}
 \widetilde{\hat{\rho}}_a\leq 2^{-H_*}\hat{\sigma}_Q,
 \quad
 \tr\hat{\sigma}_Q=1 .
 \label{eq:witness}
\end{eqnarray}
In the application below we can fix the entire input sequence $\XX=x$ in place of $C=c$, since it is also independent of the mask, $Q$, and $J$ on acceptance.

For a message $y\in\{0,1\}^m$, denote by $\hat{D}^{c,y}_S$ the effect for producing the subset $S\subset\{1,\ldots,d\}$ of size at most $L$. All subsequent processing is absorbed in this measurement. Include the empty set among the outcomes. The effect for including $j$ is $\hat{D}^{c,y}_j=\sum_{S\ni j}\hat{D}^{c,y}_S$, so
\begin{eqnarray}
 \sum_j\hat{D}^{c,y}_j
 =\sum_S |S|\hat{D}^{c,y}_S\leq L\Id_Q .
 \label{eq:list-effects}
\end{eqnarray}
The notation for an inclusion effect refers to an index, as distinguished from a subset outcome. On the witness the probability of success is bounded by
\begin{eqnarray}
 &&\frac1d\sum_y\sum_j
 \tr\!\left(\hat{D}^{c,y}_j
       \widetilde{\hat{\rho}}_{y\oplus c_j}\right)\nonumber\\
 &&\quad\leq\frac{2^{-H_*}}d\sum_y
 \tr\!\left[\left(\sum_j\hat{D}^{c,y}_j\right)\hat{\sigma}_Q\right]
 \nonumber\\
 &&\quad\leq\frac{L2^{m-H_*}}d .
 \label{eq:list-proof}
\end{eqnarray}
This sum uses one mask value for each pair $(y,j)$, even if columns coincide. Appending a uniform $J$, computing the message, and measuring for success together constitute one channel followed by a binary decision. The change in the probability of this event is at most the generalized trace distance, bounded by the purified distance $\epss$~\cite{Tomamichel2016}. The smoothing error is therefore charged only once, with no conditioning on a particular message. This proves Eq.~(\ref{eq:decode}).
\end{proof}

\subsection{How many concepts can one hypothesis approximate?}

For any fixed $h$, put $b_h(x)=\Exp[(-1)^{h(x)}]$, where the expectation is over prediction randomness only. Then $|b_h(x)|\leq1$ and
\begin{eqnarray}
 \langle b_h,f_j\rangle_{\dd}=1-2\Loss_j(h).
\end{eqnarray}
Let $S(h)=\{j:\Loss_j(h)\leq\epsilon\}$. Subtracting the orthogonal projection of $b_h$ onto the span of the $f_j$ gives
\begin{eqnarray}
 |S(h)|(1-2\epsilon)^2
 &\leq&\sum_{j=1}^d |\langle b_h,f_j\rangle_{\dd}|^2
 \nonumber\\
 &\leq&\Exp_{X\sim\dd}[b_h(X)^2]\leq1 .
 \label{eq:bessel}
\end{eqnarray}
For $\epsilon<1/4$ one can do better. For every $j\ne l$,
\begin{eqnarray}
 \Loss_j(h)+\Loss_l(h)
 \geq\Pr\{c_j(X)\ne c_l(X)\}=1/2,
 \label{eq:separate}
\end{eqnarray}
since at least one prediction is in error at a point of disagreement, using the same prediction for both comparisons. Thus, $|S(h)|\leq\LL$ for the two cases in Eq.~(\ref{eq:list}). The map from a hypothesis to this finite list need only exist. It need not be efficient. In particular, an arbitrary measurement with a classical hypothesis as outcome can be grouped according to $S(h)$. At $\epsilon<1/4$, the best probability of learning is exactly the best probability of identifying the index, since an identified index also gives a perfect predictor.

\subsection{Sampling, training, and validation}

\begin{proof}[Proof of Theorem~\ref{thm:finite}]
We begin with Bob. Fix $J=j$ and the full string of game losses in chronological order. Its law is immaterial. Write $\bar Z_T=H/k$ for the mean loss in the test and $\bar Z_G$ for the mean of the remaining $m$ positions. If the test passes and more than $r$ losses remain, then
\begin{eqnarray}
 L_N-\bar Z_T=\frac{m}{N}(\bar Z_G-\bar Z_T)
 >\frac{m}{N}(q-t).
\end{eqnarray}
The test is a uniform sample without replacement. The lower tail form of Hoeffding's inequality applied to this fixed string~\cite{BM2015} gives
\begin{eqnarray}
 \Pr(\Omega,\ m\bar Z_G>r\mid J=j)\leq \btest
 \label{eq:sampling}
\end{eqnarray}
after averaging over strings.

On the remaining accepted trials the true hypothesis has at most $r$ training errors. Fix the permutation $\pi$ and the error pattern. Write $e_i=A_i\oplus B_i$ in retained order. For each particular $l\ne j$ the disagreement on training input $i$ is
\begin{eqnarray}
 c_l(X_i)\oplus\widetilde Y_i
 =c_l(X_i)\oplus c_j(X_i)\oplus e_i .
\end{eqnarray}
It is fair by Eq.~(\ref{eq:ortho}), and independent across $i$ because the inputs were drawn independently after the test. We have not fixed the values of the target column. Thus, for this competitor the count has the $\mathrm{Bin}(n,1/2)$ law. No independence across different $l$ is needed. Counting all ties against Bob and taking the union bound gives, under this conditioning,
\begin{eqnarray}
 \Pr(h_{\rm B}\ne c_j)
 \leq (d-1)2^{-n}\sum_{i=0}^r\binom ni
 \leq\btrain .
 \label{eq:train}
\end{eqnarray}
For $p=r/n\in(0,1/2)$, each factor $p^i(1-p)^{n-i}$ with $i\leq r$ is at least $2^{-nh_2(p)}$. The binomial expansion gives the last step. At $r=0$ the sum is one. This also gives $\Lambda\leq k[1+h_2(t)]$.

For validation, fix the test set and full loss string, leaving the order of the retained positions random. Suppose there are at most $r$ retained losses. Expose the validation positions first in their assigned order. Before each draw at least $n+1$ positions remain, at most $r$ of which are erroneous. Whatever has been exposed, the next bit is correct with probability at least $1-r/(n+1)$. By successive conditioning, each disjoint block of $M_H$ positions has conditional probability at least $(1-r/(n+1))^{M_H}$ of containing no loss. The probability that none of the $\lfloor v/M_H\rfloor$ blocks is clean is at most $\bval$. If the selected hypothesis is correct, a clean block ensures completion. Bounding the two failure events separately avoids imposing the training decision on the distribution of validation positions. Together with Eq.~(\ref{eq:sampling}) this proves Eq.~(\ref{eq:finiteB}).

For Eve, suppose first that $\acc\geq p_\star$. Use the normalized accepted state without restricting the undisclosed losses. Equation~(\ref{eq:entropy}) and the independence of the fresh inputs give Eq.~(\ref{eq:indep}) on that state. Applying Lemma~\ref{lem:mask} to $S(h_{\rm E})$ and averaging over the public inputs proves the conditional bound $\beve$. Adding the two failure bounds gives
\begin{eqnarray*}
 \Pr\{\Omega\cap(\BB^c\cup\EE)\}
 \leq\btest+\acc(\btrain+\bval+\beve).
\end{eqnarray*}
If $\acc<p_\star$, the left side is bounded directly by $p_\star$. This proves Eq.~(\ref{eq:finite}) for every strategy. The argument does not require independence between Bob's and Eve's outcomes.

On abort Eve's state and public record are independent of $J$. Hence, for any output $h$, the conditional probability of $J\in S(h)$ is at most $\LL/d$. Adding the two branches gives the asserted upper bound on $\PE$. Bob succeeds only on $\Omega$, and
\begin{eqnarray}
 \Pr(\BB\cap\EE^c)
 =\acc-\Pr\{\Omega\cap(\BB^c\cup\EE)\}.
 \label{eq:joint-exact}
\end{eqnarray}
Taking the infimum and using Eq.~(\ref{eq:finiteB}) separately for each $j$ proves the remaining claims.
\end{proof}

\subsection{The limiting interval}

\begin{proof}[Proof of Theorem~\ref{thm:main}]
By the strict upper inequality in Eq.~(\ref{eq:interval}), choose a fixed $q$ with $u<q<1/2$ and $R<1-h_2(q)$. Eventually $t_n<q$, $r/n\to q$ and $2r<n$. The sampling error tends to zero exponentially in $k$ since $m/N\to1$ and $q-t_n$ stays positive. The training term decreases exponentially in $n$ by the choice of $q$. Since $M_H$ is fixed, the base in $\bval$ tends to $1-(1-q)^{M_H}<1$.

Consider the positive margin $\xi=R-1+g(u)$. Let $\gamma=k/N$ and choose
\begin{eqnarray}
 \lambda&=&\frac{\xi}{324\ln2},
 \quad
 \mu=\frac{\lambda\xi}{24},
 \nonumber\\
 \alpha&=&1+\lambda\gamma,
 \quad
 p_\star=\epss=2^{-\mu k}.
 \label{eq:choice}
\end{eqnarray}
These are admissible for sufficiently large $n$. In Eq.~(\ref{eq:geat-delta}), $w/\gamma\to\lambda$, $\gamma V^2\to81$, and $K$ stays bounded. Moreover,
\begin{eqnarray}
 \log_2(1/p_0)&=&\mu k+\log_2(N+1),\nonumber\\
 N(\alpha-1)&=&\lambda k .
\end{eqnarray}
Since $\log_2(N+1)=o(k)$, we get
\begin{eqnarray}
 \lim_{n\to\infty}\frac{\Delta}{N}
 =\frac{81\ln2}{2}\lambda+\frac{3\mu}{\lambda}
 =\frac{\xi}{4}.
 \label{eq:margin}
\end{eqnarray}
The price of demanding a small failure probability is retained in this limit. Using $\Lambda\leq2k$, $N/n,m/n\to1$ and $g(t_n)\to g(u)$ gives
\begin{eqnarray}
 \frac{m-H_*-\log_2 d+\log_2\LL}{n}
 \longrightarrow-\frac{3\xi}{4}.
\end{eqnarray}
Indeed $\LL$ is bounded independently of $n$ for every fixed $\epsilon<1/2$. In particular $\beve\leq2^{-\mu k}+2^{-\xi n/2}$ eventually. The finite sum of error bounds in Eq.~(\ref{eq:all}) is at most $2^{-c\sqrt n}$ for some $c>0$ and all large $n$. None of the choices depends on the device strategy. Equation~(\ref{eq:main}) follows, including for a device that always fails. Since $d\to\infty$ and $\PJ\leq\acc$, the three limits in Eq.~(\ref{eq:equiv}) are equivalent.
\end{proof}

For the coordinate example, the uniform target bound also has a minimax interpretation. Given any strategy, first permute the columns uniformly, apply the strategy with the permuted public data, and undo the permutation on its predictor's input coordinates. For each fixed true index, the index in the permuted problem is uniform, and the corresponding true label string is unchanged. Invariance of the input law shows that the new strategy has the former average success for every index. Hence, $\sup_{\mathcal A}\min_j\Pr(\EE\mid J=j)=\PE$ in this example. The proof of Theorem~\ref{thm:main} does not require this symmetry.

\section{The probability of completing the protocol}\label{app:complete}

\subsection{The sampling distribution}

Let $D=\sum_i Z_i$. Given the loss string, each $k$-subset is equally likely. With impossible binomial coefficients set to zero, put
\begin{eqnarray}
 F_{N,k,\ell}(d')&=&\sum_{j=0}^\ell
 \frac{\binom{d'}j\binom{N-d'}{k-j}}{\binom Nk},\nonumber\\
 \acc&=&\Exp F_{N,k,\ell}(D).
 \label{eq:kernel}
\end{eqnarray}
The conditional distribution depends only on $D$. This conclusion does not require the losses themselves to be exchangeable. For Fig.~\ref{fig:memory} the two pass probabilities are $F_{N,k,\ell}(h)$ and $[1+F_{N,k,\ell}(2h)]/2$. Their respective limits follow from concentration of the sampled fraction around the realized fraction, since $0.03<0.04<0.06$.

\begin{proof}[Proof of Theorem~\ref{thm:complete}]
We compare sampling with and without replacement explicitly~\cite{Stam1978}. At a fixed count $d'$, write $p=d'/N$. Let $P$ be the law of the ordered sample and $P'$ the law of $k$ independent $\mathrm{Bernoulli}(p)$ draws. The cases $p=0,1$ give identical laws. For $0<p<1$, write $H_j$ for the number of ones among the first $j$ draws. The next conditional probability under $P$ is $s_j=(d'-H_j)/(N-j)$. Any two distinct draws have covariance $-p(1-p)/(N-1)$, by counting ordered pairs of ones. Therefore,
\begin{eqnarray}
 \Exp H_j=jp,
 \quad
 {\rm Var}(H_j)=jp(1-p)\frac{N-j}{N-1}.
\end{eqnarray}
The chain rule for relative entropy in natural units and $\ln x\leq x-1$ give
\begin{eqnarray}
 \KL(P\Vert P')&=&\sum_{j=0}^{k-1}\Exp_P\kl(s_j\Vert p)\nonumber\\
 &\leq&\sum_{j=0}^{k-1}\frac{\Exp_P(s_j-p)^2}{p(1-p)}
 =\sum_{j=0}^{k-1}\frac{j}{(N-1)(N-j)}\nonumber\\
 &\leq&\frac{k(k-1)}{2(N-1)(N-k+1)} .
 \label{eq:comparison}
\end{eqnarray}
By Pinsker's inequality the difference in the probability of any event is bounded by $\sqrt{\KL(P\Vert P')/2}=o(1)$, uniformly over the counts.

Suppose first that $t_n\to u\in(0,1/2)$. Set $z_n=\sqrt{k}(t_n-p)$ and $\sigma^2=u(1-u)$. Along any sequence of counts with $z_n\to z$ finite, $p\to u$. The variance $kp(1-p)$ diverges and the centered summands are bounded, so the Lindeberg central limit theorem applies to the binomial count. Its standardized cutoff is $z_n/\sqrt{p(1-p)}+o(1)$, including the rounding of $kt_n$. Thus, the acceptance probability tends to $\Phi(z/\sigma)$. If $z_n\to+\infty$ or $-\infty$, Chebyshev's inequality gives limits 1 and 0, respectively. Any sequence of counts has a subsequence for which $z_n$ converges on the extended real line. If the approximation failed uniformly, a sequence with a fixed positive discrepancy would contradict the preceding argument on such a subsequence. It follows that
\begin{eqnarray}
 \acc=\Exp\Phi\left(\frac{\sqrt{k}(t_n-L_N)}{\sigma}\right)+o(1).
 \label{eq:gauss}
\end{eqnarray}
For any random variable $G_n$, $1-\Exp\Phi(G_n)$ is at least $[1-\Phi(C)]\Pr(G_n\leq C)$ for every fixed real $C$. Conversely it is at most $\Pr(G_n\leq C)+1-\Phi(C)$. Letting $C$ increase proves Eq.~(\ref{eq:complete}) for $L_N$.

The variables $Z_i-p_i$ are martingale differences. Their cross terms have zero expectation since for $i<j$ the first difference is $\mathcal F_{j-1}$-measurable. Hence,
\begin{eqnarray}
 \Exp[k(L_N-Q_N)^2] = \frac{k}{N^2}\sum_{i=1}^N\Exp[p_i(1-p_i)] \leq \frac{k}{4N}.
 \label{eq:orthogonal}
\end{eqnarray}
As $\Phi$ is Lipschitz, Eq.~(\ref{eq:gauss}) and the same criterion hold with $Q_N$.

When $t_n=0$, the chance of avoiding all marked positions is at most $(1-L_N)^k$, and the expected number of sampled losses is $kL_N$. Consequently,
\begin{eqnarray}
 1-e^{-kL_N}\leq\Pr(H>0\mid Z^N)\leq\min\{1,kL_N\}.
 \label{eq:zero}
\end{eqnarray}
Taking expectations proves the criterion for $L_N$ by boundedness and monotonicity. Passing to $Q_N$ in this case needs a sharper argument than Eq.~(\ref{eq:orthogonal}). Write $S_j=\sum_{i\leq j}Z_i$, $A'_j=\sum_{i\leq j}p_i$ and $b=N/k\to\infty$. Stop at the first $A'_j\geq b$ or at $N$, whichever comes first, and call the stopping time $\tau$. The stopped differences remain orthogonal because the decision to include round $i$ is made before its outcome. Thus,
\begin{eqnarray}
 \Exp(S_\tau-A'_\tau)^2
 \leq\Exp A'_\tau\leq b+1 .
\end{eqnarray}
It follows that $(S_\tau-A'_\tau)/b\ip0$. If $A'_N/b\ip0$, hitting $b$ is unlikely. Conversely, if $S_N/b\ip0$, then $S_\tau\leq S_N$ implies $A'_\tau/b\ip0$, so hitting $b$ is again unlikely. Off this event $\tau=N$. This proves $kL_N\ip0$ if and only if $kQ_N\ip0$. The final assertion follows from Eq.~(\ref{eq:equiv}).
\end{proof}

\subsection{A finite estimate for a conditional loss budget}

\begin{proof}[Proof of Proposition~\ref{prop:abort}]
For $Q_N$, introduce the truncated variables
\begin{eqnarray}
Y_i'=Z_i\Ind\{A'_i\leq Na\},
\quad
A'_i=\sum_{j=1}^i p_j .
\end{eqnarray}
The indicator is $\mathcal F_{i-1}$-measurable. The sum of the new conditional probabilities is at most $Na$ on every path. Also $Y_i'=Z_i$ for all $i$ on $\{Q_N\leq a\}$. This construction permits the use of a deterministic budget without selecting paths according to future outcomes.

For $L$ adapted binary variables with sum $S$ and sum of conditional probabilities at most $Lz$ almost surely, we claim
\begin{eqnarray}
 \Exp\left[\binom Sj\ \middle|\ \mathcal F_{\rm start}\right] \leq \binom Lj z^j,
 \quad
 0\leq j\leq L ,
 \label{eq:factorial}
\end{eqnarray}
where $z\geq0$ is known at the start and need not be less than one. The claim holds for $j=0$ or $L=1$. Suppose it holds at length $L-1$. Denote the first variable by $Y$, its conditional probability by $p$, and the remaining sum by $S'$. The remaining budget on either branch is at most $(L-1)w$, where $w=(Lz-p)/(L-1)\geq0$. Using
\begin{eqnarray}
 \binom Sj=\binom{S'}j+Y\binom{S'}{j-1},
\end{eqnarray}
apply the induction hypothesis after the first draw, then average. Dividing by $\binom Lj$ gives the upper bound
\begin{eqnarray}
 w^{j-1}\left(\frac{L-j}{L}w+\frac{j}{L}p\right)\leq z^j .
\end{eqnarray}
The inequality is the arithmetic and geometric mean inequality applied to $j-1$ copies of $w$ and one copy of the bracket, whose mean is $z$. This proves Eq.~(\ref{eq:factorial}), with zeroth powers set to one.

Let $H'$ be the sampled count for the truncated variables. Each set of $j$ positions is included with probability $\binom kj/\binom Nj$. Therefore,
\begin{eqnarray}
\Exp\binom{H'}j \leq \binom kj a^j,
\quad
\Exp e^{sH'} \leq (1-a+ae^s)^k,
\end{eqnarray}
The second estimate results from expanding $[1+(e^s-1)]^{H'}$. Apply Markov's inequality and set $e^s=x(1-a)/[a(1-x)]$ for $0<a<x<1$. This gives $\Pr(H'\geq kx)\leq e^{-k\kl(x\Vert a)}$. Use the limit as $s\to\infty$ for $x=1$, and $H'=0$ almost surely for $a=0$. Adding $\Pr(Q_N>a)$ proves Eq.~(\ref{eq:tail}). For $L_N$ we can instead fix a string with $D\leq Na$. The same argument uses $\binom Dj/\binom Nj\leq(D/N)^j$ directly. Finally $\kl(x\Vert a)\geq2(x-a)^2$ and $x>t$ give the quadratic estimate used in the text.
\end{proof}

The exponent cannot be increased uniformly under $Q_N\leq a$. For $0<a<u$ choose independent losses of probability $a$ using the strategy in Appendix~\ref{app:cert}. A test count of exactly $\ell+1$ has probability $\exp[-k\kl(u\Vert a)+o(k)]$ by Stirling's formula. The complementary example in Fig.~\ref{fig:memory} concerns a restriction only on marginal loss probabilities.

\subsection{Designing a tolerance that tends to the nominal value}

\begin{corollary}\label{cor:design}
Consider a family of loss processes, with the laws before sampling held fixed when comparing cutoffs. For $k\to\infty$, $k/N\to0$ and $0\leq u<1/2$, there exist predetermined $t_n\geq u$ tending to $u$ with uniformly vanishing abort probability if and only if
\begin{eqnarray}
 e_n=\sup_{\rm family}\Exp[(L_N-u)_+]\to0.
 \label{eq:design}
\end{eqnarray}
The same condition can use $Q_N$. For any fixed sequence of learning problems satisfying the other hypotheses of Theorem~\ref{thm:main} it is also equivalent to the existence of such cutoffs giving uniform convergence of $\PJ$ to one.
\end{corollary}
\begin{proof}
Since $\Exp(H/k\mid Z^N)=L_N$, Jensen's inequality gives
\begin{eqnarray}
 \Exp[(L_N-u)_+]
 &\leq&\Exp[(H/k-u)_+]\nonumber\\
 &\leq&t_n-u+1-\acc .
\end{eqnarray}
Conversely, let $\bar e_n\geq e_n$ tend to zero. Set $s_n=\max\{2\sqrt{\bar e_n},k^{-1/4}\}$ and $t_n=u+s_n$ when this is below $1/2$, using $u$ for earlier sizes. Apply Eq.~(\ref{eq:tail}) to $L_N$ with $a=u+s_n/2$ and use Markov's inequality to obtain
\begin{eqnarray}
 1-\acc&\leq& 2\bar e_n/s_n+e^{-ks_n^2/2}\nonumber\\
 &\leq&\sqrt{\bar e_n}+e^{-\sqrt{k}/2}.
\end{eqnarray}
Equation~(\ref{eq:orthogonal}) yields $\Exp|L_N-Q_N|\leq1/(2\sqrt N)$, and the positive part is Lipschitz. Equation~(\ref{eq:main}) gives the last equivalence.
\end{proof}

If the implementation itself responds to the announced cutoff, the sufficient bound must hold for the actual strategy. A uniform envelope over the possible choices suffices.

\subsection{Two limiting cases}

\emph{Only the mean is specified.} For $k\to\infty$, $k/N\to0$, and fixed $0<u<1/2$, knowledge of $\Exp L_N\leq a$ alone gives the following worst case,
\begin{eqnarray}
 \lim_{n\to\infty}\sup_{\Exp L_N\leq a}\Pr(H>ku)=\min\{1,a/u\}.
 \label{eq:worst}
\end{eqnarray}
Indeed Markov's inequality gives $\Pr(H>ku)\leq ka/(\ell+1)$. With probability $\min\{1,aN/d'\}$ choose a uniformly shifted block of $d'=\lceil N(u+k^{-1/4})\rceil$ losses, and use zero losses otherwise. This is a physical strategy for large $N$ by the construction in Sec.~\ref{sec:complete}. The first branch is rejected with probability approaching one by Eq.~(\ref{eq:gauss}). This proves equality in the limit.

\emph{A prescribed cutoff tending to zero.} For $k=v=\lceil\sqrt n\rceil$, suppose $t_n\to0$ and put $b_n=\lfloor kt_n\rfloor+1$. For either $Y_N=L_N$ or $Q_N$, acceptance tends to one exactly under the following conditions on every indicated subsequence,
\begin{eqnarray}
&& kY_N \ip 0\quad\text{if $b_n$ is bounded}, \nonumber \\
&& (b_n-kY_N)/\sqrt{b_n} \ip + \infty\quad\text{if $b_n\to\infty$}.
 \label{eq:small}
\end{eqnarray}
To prove this, first use $Y_N=L_N$. The uniform comparison in Eq.~(\ref{eq:comparison}) reduces the problem to a binomial count with mean $\nu=kL_N$. On subsequences with $b_n\leq B$, the union bound gives sufficiency. If $\nu\geq c>0$ with nonvanishing probability, the rejection probability on these counts is bounded below, up to $o(1)$, by $\Pr\{\mathrm{Bin}(k,c/k)\geq B\}$. Its Poisson limit is positive. For $b=b_n\to\infty$ at deterministic counts, a finite limit of $(b-\nu)/\sqrt b$ implies $\nu/b\to1$ and $L_N\to0$. The binomial central limit theorem then gives pass probability $\Phi((b-\nu)/\sqrt b)+o(1)$. For limits $+\infty$ and $-\infty$ the contrary tail is bounded by $\nu/(b-\nu)^2\to0$. The uniform subsequence and averaging arguments of Eq.~(\ref{eq:gauss}) now apply. For $Q_N$, use the stopped argument following Eq.~(\ref{eq:zero}) in the bounded case, and $\Exp[k^2(L_N-Q_N)^2/b]\leq k^2/(4Nb)\to0$ in the other. Every subsequence admits a further subsequence of one of these two types.

\subsection{Exponential convergence}

For $k=v=\lceil\sqrt n\rceil$ and $t_n\to u\in(0,1/2)$, the following refinement separates slow completion from exponentially fast completion. There is a $c>0$ such that $1-\acc\leq e^{-ck}$ eventually if and only if, for some $0<a<u$ and $c'>0$, $\Pr(L_N>a)\leq e^{-c'k}$ eventually. The same equivalence holds for $Q_N$ with possibly different constants.

Sufficiency is immediate from Eq.~(\ref{eq:tail}). For necessity choose $0<a<u$ so close to $u$ that $\kl(u\Vert a)<c/2$. Take $d'=\lceil Na\rceil$ and $b=\ell+1$. For a fixed sample, adding lost positions can only increase the sampled count. Thus, the rejection probability at every count $D>Na$ is bounded below by the probability of exactly $b$ sampled losses at count $d'$. This mass is
\begin{eqnarray}
 \binom kb\frac{(d')_b(N-d')_{k-b}}{(N)_k}
 =e^{-k\kl(u\Vert a)+o(k)},
\end{eqnarray}
where $(y)_i=y(y-1)\cdots(y-i+1)$. For $y$ proportional to $N$ and $i\leq k$, summing $\ln(1-j/y)$ gives $\ln(y)_i=i\ln y+O(k^2/N)$. Applying Stirling's formula to the binomial coefficient proves the estimate. Multiplication by $\Pr(L_N>a)$ now gives the required tail bound. For $a<a'<u$ the conditional bounded-variable inequality~\cite{BM2015} gives
\begin{eqnarray}
 \Pr(Q_N>a')\leq\Pr(L_N>a)+e^{-2N(a'-a)^2}.
\end{eqnarray}
Indeed $\Exp[e^{s(p_i-Z_i)}\mid\mathcal F_{i-1}]\leq e^{s^2/8}$, which one iterates before taking $s=4(a'-a)$. By Eq.~(\ref{eq:main}), $1-\acc\leq 1-\PJ\leq1-\acc+\eta_n$ at an interior rate. Thus, the same criterion characterizes exponential convergence of the learning probability in $k$. For $t=0$ one has $(k/N)\Pr(D>0)\leq1-\acc\leq\Pr(D>0)$ by considering a single marked loss. In this case exponential convergence is equivalent to exponential decay of $\Pr(D>0)$ since $\ln(N/k)=o(k)$.

\section{Comparison with independent devices}\label{app:product}

Here the full resource, including Eve's system before her final processing, is a product of identical states over rounds. The devices use the same local measurements without memory. Eve may still perform one joint measurement. Suppose the loss probability $z$ is bounded above by $u<1/2$. For the moment $u$ is a given bound on the channel. We first count only the $m$ learning labels.

\subsection{A budget for Bob for an arbitrary finite class}

For this part alone, we drop Eq.~(\ref{eq:ortho}). Take $0<\delta,\beta<1$ and $q_0=1-u-(1-2u)\epsilon$. In the notation of Sec.~\ref{sec:protocol}, a sufficient budget for Bob's error and validation requirements is~\cite{Bang2026}
\begin{eqnarray}
 n&\geq&\left\lceil
 \frac{2\ln[2d/(\beta\delta)]}{\epsilon^2(1-2u)^2}
 \right\rceil,\nonumber\\
 v&\geq&M_H\left\lceil
 \frac{\ln[1/((1-\beta)\delta)]}{-\ln(1-q_0^{M_H})}
 \right\rceil .
 \label{eq:finite-class}
\end{eqnarray}
To verify this, compare the loss of each candidate to the loss of $c_j$ on the same example. Their difference lies in $[-1,1]$ and has expectation $(1-2z)\Loss_j(h)$. For a candidate with $\Loss_j(h)>\epsilon$, Hoeffding's inequality bounds the probability that its empirical difference is nonpositive by $e^{-n(1-2u)^2\epsilon^2/2}$. Summing over the class gives at most $\beta\delta$ under Eq.~(\ref{eq:finite-class}). For any good frozen hypothesis the independent validation checks succeed with probability
\begin{eqnarray}
 1-z-(1-2z)\Loss_j(h)\geq q_0.
\end{eqnarray}
The probability that all disjoint blocks fail to yield a run is at most $(1-q_0^{M_H})^{\lfloor v/M_H\rfloor}\leq(1-\beta)\delta$. This proves the budget. The bound for Eve requires separate information on the class.

For a separate set of $k$ independent tests, let $\bar z$ be their observed loss fraction and $b_k=\sqrt{\ln(1/\delta_{\rm t})/(2k)}$, where $0<\delta_{\rm t}<1$. Accept if $\bar z+b_k\leq u$. For $z>u$ the probability of accepting is at most $\delta_{\rm t}$. For $z\leq u$ the independent learning result applies to each accepted test record of positive probability. Thus, the probability of accepting with either $z>u$ or failure by Bob is at most $\max\{\delta_{\rm t},\delta\}$. When $z\leq u-\zeta$ and $\zeta>b_k$, the probability of rejection is at most $e^{-2k(\zeta-b_k)^2}$. This test with a statistical margin is a separate comparison to the protocol in Sec.~\ref{sec:protocol}.

\subsection{A small instance for the coordinate functions}

Let $X$ be a uniform $d$-bit string, $c_j(x)=x_j$ and $\epsilon<1/4$. Put
\begin{eqnarray}
 F_n(a)&=&2^{-n}\sum_{i=0}^a\binom ni,\nonumber\\
 L_n(u)&=&\sum_{a=0}^n\binom na u^a(1-u)^{n-a}
 [1-F_n(a)]^{d-1}.
 \label{eq:strict}
\end{eqnarray}
The true column has a $\mathrm{Bin}(n,z)$ number of disagreements. Conditional on that column and its error positions, the wrong columns here are independent and uniform. Each has probability $F_n(a)$ of at most $a$ disagreements. This gives $L_n(z)$ as the probability of a strict win. Let $V_v(z)$ be the probability of a run of $M_H$ successes in $v$ independent trials, with success probability $1-z$. Generating the error indicators by thresholding independent uniform numbers shows that both $L_n$ and $V_v$ are nonincreasing. On a strict win the validation sample is independent of training. Thus, Bob succeeds with probability at least $L_n(u)V_v(u)$.

For Eve, use $\hat{\sigma}_y$ from Appendix~\ref{app:bit} and let
\begin{eqnarray}
 \hat{G}=\tfrac12\left(\hat{\sigma}_0+\hat{\sigma}_1+
 |\hat{\sigma}_0-\hat{\sigma}_1|\right).
\end{eqnarray}
The positive and negative parts of the difference show $\hat{G}\geq\hat{\sigma}_y$ for both $y$, and $\tr\hat{G}=2p_g\leq1+\Tb(u)$. Given a fixed public design $x$ and a fixed $j$, the state delivered to Eve before any joint measurement obeys
\begin{eqnarray}
 \hat{\rho}_{j,x}=\bigotimes_{i=1}^m\hat{\sigma}_{c_j(x_i)}
 \leq \hat{G}^{\otimes m}.
 \label{eq:prod}
\end{eqnarray}
Tensoring the positive inequalities one factor at a time proves the last step. No product structure is claimed after averaging over $j$. For any decoding effects $\hat D_j$ with sum at most $\Id$, Eq.~(\ref{eq:separate}) and Eq.~(\ref{eq:prod}) yield
\begin{eqnarray}
 \frac1d\sum_j\tr(\hat D_j\hat{\rho}_{j,x})
 \leq\frac{(\tr\hat G)^m}{d}
 \leq\frac{[1+\Tb(u)]^m}{d}.
 \label{eq:product-guess}
\end{eqnarray}
Averaging over $x$ and taking the supremum proves this bound for any Eve. Subtracting it from $L_n(u)V_v(u)$ gives a lower bound on the probability of simultaneous success by Bob and failure by Eve.

To compute $V_v(u)$ let $w_{i,j}$ be the probability of no completed run and $j$ trailing matches after $i$ checks. Start at $w_{0,0}=1$ with other entries zero. For $1\leq j<M_H$,
\begin{eqnarray}
 w_{i+1,0}&=&u\sum_{j'=0}^{M_H-1}w_{i,j'},\nonumber\\
 w_{i+1,j}&=&(1-u)w_{i,j-1}.
\end{eqnarray}
The missing mass $1-\sum_jw_{v,j}$ equals $V_v(u)$. For $u=0.01$, $d=2^{20}$, $n=40$, $v=4$, $M_H=2$ and $\epsilon=0.1$, $1-V_4(u)=u^2(3-2u)$. Direct evaluation gives
\begin{eqnarray}
 L_{40}(u)V_4(u)&>&0.99949428,\nonumber\\
 1.2325^{44}/2^{20}&<&0.00941944.
\end{eqnarray}
The difference exceeds $0.99007484$. These estimates use rational binomial weights and outward rounding after each multiplication in computing the large powers in Eq.~(\ref{eq:strict}). A parameter estimation cost must be added if the upper bound on $z$ is not given.

\subsection{Why the limiting interval is unchanged}

Equation~(\ref{eq:product-guess}) by itself requires $R>\log_2[1+\Tb(u)]$ to force the probability to zero. The full interval in Eq.~(\ref{eq:interval}) can be recovered independently in the product model. We include a short derivation, related to the strong converse for classical communication over a quantum channel~\cite{Mosonyi2017}.

Let $\hat{\omega}=(\hat{\sigma}_0+\hat{\sigma}_1)/2$. For either signal $\hat{\rho}=\hat{\sigma}_y$, Appendix~\ref{app:bit} with mixing weight $1/2$ gives
\begin{eqnarray}
 \hat{\rho}\leq2\hat{\omega},
 \quad
 D_{\rm bit}(\hat{\rho}\Vert\hat{\omega})\leq\Tb(u).
\end{eqnarray}
Work on the support of $\hat{\omega}$. Denote eigenvalues and eigenvectors of the two operators by $(p_i,\ket{i})$ and $(q_j,\ket{j'})$, respectively. Use weights $p_i|\braket{i}{j'}|^2$ on pairs of positive weight, and let $Z=\ln(p_i/q_j)$. For $0<s<1$,
\begin{eqnarray}
 \Exp Z&=&(\ln2)D_{\rm bit}(\hat{\rho}\Vert\hat{\omega}),\nonumber\\
 \Exp e^{sZ}&=&\tr(\hat{\rho}^{1+s}\hat{\omega}^{-s})=:M_s,\nonumber\\
 \Exp e^{-Z}&\leq&1, \nonumber \\
 \Exp e^Z&=&\tr(\hat{\rho}^2\hat{\omega}^{-1})\leq2.
\end{eqnarray}
The first inequality follows by summing the $q_j$ weights over the support of $\hat{\rho}$. For the last, $\hat{\omega}^{-1/2}\hat{\rho}\hat{\omega}^{-1/2}\leq2\Id$ and equality of the norms of an operator and its adjoint imply $\hat{\rho}^{1/2}\hat{\omega}^{-1}\hat{\rho}^{1/2}\leq2\Id$. Multiply on both sides by $\hat{\rho}^{1/2}$ and take the trace. Expanding the exponential gives $e^{sz}\leq1+sz+s^2(e^z+e^{-z})$. Hence,
\begin{eqnarray}
 \log_2 M_s\leq s\Tb(u)+3s^2/\ln2.
 \label{eq:moment}
\end{eqnarray}
For any effect $\hat P$ let $a=\tr(\hat{\rho}\hat P)$ and $b=\tr(\hat{\omega}\hat P)$. Insert the two bases in the trace for $a$ and use Cauchy--Schwarz to obtain
\begin{eqnarray}
 a^2&=&\left|\sum_{ij}p_i\braket{i}{j'}\bra{j'}\hat P\ket{i}\right|^2
 \nonumber\\
 &\leq&M_s\sum_{ij}p_i^{1-s}q_j^s|\bra{j'}\hat P\ket{i}|^2\nonumber\\
 &\leq&M_s a^{1-s}b^s.
\end{eqnarray}
For the last inequality, apply H\"older's inequality to the sum. The two factors are $[\tr(\hat{\rho}\hat P^2)]^{1-s}$ and $[\tr(\hat{\omega}\hat P^2)]^s$. Now use $\hat P^2\leq\hat P$. The resulting estimate $a\leq M_s^{1/(1+s)}b^{s/(1+s)}$ also holds when $a=0$.

Apply this last argument to the complete product states in Eq.~(\ref{eq:prod}) relative to $\hat{\omega}^{\otimes m}$, with the inclusion effects of Eq.~(\ref{eq:list-effects}). Their reference probabilities sum to at most $\LL$. The moments multiply, so Eq.~(\ref{eq:moment}) and concavity of $b^{s/(1+s)}$ give
\begin{eqnarray}
 \PE\leq 2^{-\frac{s}{1+s}
 [\log_2(d/\LL)-m(\Tb(u)+3s/\ln2)]}.
\end{eqnarray}
For $\log_2 d/n\to R>\Tb(u)$ and $v=o(n)$ choose a sufficiently small fixed $s>0$ to make the exponent negative and linear in $n$. For Bob, choose $u<q<1/2$ with $R<1-h_2(q)$. The true training count exceeds $nq$ with probability at most $e^{-2n(q-u)^2}$. The full union bound in Eq.~(\ref{eq:train}) with $r=\lfloor nq\rfloor$ also tends to zero. Independent disjoint validation blocks fail with probability at most $[1-(1-u)^{M_H}]^{\lfloor v/M_H\rfloor}$, which vanishes if $v\to\infty$. These are precisely the two sufficient asymptotic endpoints obtained for sequential devices, with the latter requiring the completeness analysis of Sec.~\ref{sec:complete}.

\section{Finite budgets and numerical checks}\label{app:numeric}

\subsection{A bound with explicit rounding}

Consider $N=10^6$, $k=2\times10^5$, $n=799900$, $v=100$, $d=2^{560000}$, $t=0.01$, $\epsilon=0.1$ and $M_H=2$. Use $q=0.02$, $\alpha=1+1/2000$ and $\epss=p_\star=2^{-20}$. No assumption on the individual conditional probabilities is required. Suppose either $Q_N\leq0.005$ or $L_N\leq0.005$ almost surely, with the same choice of variable on all trials. Proposition~\ref{prop:abort} gives
\begin{eqnarray}
 1-\acc &\leq& \left(\frac{1000}{2001}\right)^{2001}\left(\frac{199000}{197999}\right)^{197999}\nonumber\\
 &<&7\times10^{-170}.
\end{eqnarray}
For example, a uniformly shifted block of 5000 losses meets the condition on $L_N$.

Here $w=1/1999$, $V<26$, $K<300$, and $\log_2(1/p_0)<40$. The three contributions to $\Delta$, in the order of Eq.~(\ref{eq:geat-delta}), are less than $119000$, $100$, and $163000$ bits, respectively. The estimates follow by substitution, using $2/3<\ln2<7/10$, $e<3$, $33^2<2^{11}$, and $2^{13/1999}<1.01$. Since $h_2(0.01)<0.09$, $\Lambda<218000$, so $H_*>267400$. As $m=800000$, we have $m-H_*-\log_2 d<-27400$.

For Bob, $r=16000$, $r/n<1/40$, $h_2(1/40)<0.17$, and $1-[1-r/(n+1)]^2<1/20$. It follows that
\begin{eqnarray}
 \btest+\btrain+\bval
 &<& e^{-25.6}+2^{-100000}+20^{-50}\nonumber\\
 &<&8\times10^{-12}.
\end{eqnarray}
Hence, $\bjoint<9.54\times10^{-7}$. Including the probability of abort yields
\begin{eqnarray}
\PJ>0.99999904.
\end{eqnarray}
We check these comparisons using only integers and rational numbers. This example gives a sufficient budget. It does not estimate the least possible budget.

\subsection{How the interval in Fig.~\ref{fig:allocation} was computed}

Choose $b=2^{-23}$, $\epss=p_\star=b$, $t=0.01$, $M_H=2$, $v=100$, $\epsilon=0.1$, and $Q_N\leq a=0.005$ almost surely. For each $N$ in Table~\ref{tab:budget} and integer test percentage from 1 to 60, use
\begin{eqnarray}
 q=t+\frac{N}{m}\sqrt{\frac{\ln(1/b)}{2k}},
 \quad
 r=\lfloor mq\rfloor .
\end{eqnarray}
Then $\btest=b$. Among $401$ orders $\alpha=1+10^{-6+j/100}$, $j=0,\ldots,400$, take the one minimizing $\Delta$ for that allocation. Replace the exact disclosure cost by its upper bound $k[1+h_2(t)]$ and put
\begin{eqnarray}
 H_{\rm low}&=&Ng(t)-\Delta-k[1+h_2(t)],\nonumber\\
 s_-&=&\max\{1,\lceil m-H_{\rm low}+23\rceil+1\},\nonumber\\
 s_+&=&\lfloor n[1-h_2(r/n)]-23\rfloor-1 .
 \label{eq:num}
\end{eqnarray}
We use integer $s=\log_2 d$ and retain a one-bit safety margin at either end. Require $q<1/2$, $2r<n$, $\bval\leq b$, $k\kl((\ell+1)/k\Vert a)\geq\ln(1/b)$, and $s_-\leq s_+$. Then $\btrain\leq b/2$ and $\beve\leq b+b/2$ since $\LL=1$. Thus, $\bjoint\leq4b$. Including at most $b$ for abort gives the stated $1-5b$ joint guarantee for the entire interval.

\begin{table}[t]
\centering
\setlength{\tabcolsep}{7pt}
\begin{tabular}{@{}rrrrr@{}}
\toprule
$N$&$k/N$&$s_-$&$s_+$&$(s_+-s_-)/N$\\
\midrule
$5\times10^5$&$19\%$&326251&344644&0.03679\\
$10^6$&$15\%$&561121&736518&0.17540\\
$10^7$&$7\%$&3787284&8332807&0.45455\\
$10^8$&$3\%$&30091017&88101262&0.58010\\
\bottomrule
\end{tabular}
\caption{Largest width among the allocations examined in Fig.~\ref{fig:allocation}. The endpoints count bits specifying a target. The width is divided by the total number of games, including testing and validation.}
\label{tab:budget}
\end{table}

We evaluate the bounds in double precision and repeat the calculation independently with 80 decimal digits. The second calculation checks all 96240 choices of order and the rounded endpoints. Of the 240 allocations, 181 meet all conditions. We plot zero width for the others. At no step is it necessary to generate $2^s$ columns.

\subsection{Finite counting checks}

For Fig.~\ref{fig:memory} we evaluate Eq.~(\ref{eq:kernel}) by integer arithmetic before converting the final ratios for display. To check Eq.~(\ref{eq:list}) for small parity classes we enumerate all binary classifiers on two and three input bits. The probability estimates can also be tested independently of any particular quantum implementation. For example, we allow the next loss probability to depend on the entire sequence of earlier bits, taking values in $\{0,1/4,1/2,3/4,1\}$. For a fixed $N,k,\ell,a$ the terminal payoff is
\begin{eqnarray}
 1-F_{N,k,\ell}(D)-\Ind\Big\{\sum_{i=1}^N p_i>Na\Big\}.
\end{eqnarray}
Working backwards, maximize the conditional expected payoff at each node over the five choices, retaining the number of losses and the remaining budget. A negative budget stays negative. This recursion maximizes $1-\acc-\Pr(Q_N>a)$ over the specified finite family. The check covers 2900 choices of parameters up to $N=9$. These finite counts supplement the general argument in Appendix~\ref{app:complete}.

\bibliographystyle{apsrev4-2}
\bibliography{refs_DI_PAC}
\end{document}